\documentclass[aps,prd,longbibliography,preprintnumbers,nofootinbib,
superscriptaddress,amsmath,floatfix,10pt]{revtex4}

\usepackage{amssymb}  
\usepackage{amsmath}
\usepackage{hyperref}
\usepackage{graphicx
}

\usepackage{exscale}
\usepackage{bbold}
\usepackage{textcomp}
\usepackage{enumerate}
\usepackage [english]{babel}
\usepackage[utf8]{inputenc}
\usepackage [autostyle, english = american]{csquotes}
\MakeOuterQuote{"}
\usepackage{gensymb}

\usepackage{color}

\usepackage[normalem]{ulem}  

\newcommand{\non}{\nonumber\\}

\newcommand{\be}{\begin{equation}}
\newcommand{\ee}{\end{equation}}
\newcommand{\bea}{\begin{eqnarray}}
\newcommand{\eea}{\end{eqnarray}}
\newcommand{\ba}[1]{\begin{array}{#1}}
\newcommand{\ea}{\end{array}}

\newcommand{\ukk}{u_{\mathrm{KK}}}

\newcommand{\Mkk}{M_{\mathrm{KK}}}

\newcommand{\nbq}{\bar{n}_{B}Q}

\begin{document}


\title{Chiral density wave in holographic nuclear matter}

\author{Nicolas Kovensky}
\email{nicolas.kovensky@iflp.unlp.edu.ar}
\affiliation{Instituto de F\'isica de La Plata - CONICET
Diagonal 113 e/ 63 y 64, 1900 - La Plata, Argentina}

\author{Orestis Papadopoulos}
\email{op1g19@soton.ac.uk}
\affiliation{Mathematical Sciences and STAG Research Centre, University of Southampton, Southampton SO17 1BJ, United Kingdom}

\author{Andreas Schmitt}
\email{a.schmitt@soton.ac.uk}
\affiliation{Mathematical Sciences and STAG Research Centre, University of Southampton, Southampton SO17 1BJ, United Kingdom}

\date{15 December 2026}


\begin{abstract} 
We construct a chiral density wave in a nuclear medium within the holographic Witten-Sakai-Sugimoto model. Nuclear matter is modeled by a spatially homogeneous ansatz and the chiral density wave is implemented via anisotropic boundary conditions of the gauge fields on the flavor branes. We find that the nuclear chiral density wave is energetically preferred over isotropic nuclear matter for all values of the chemical potential at zero temperature. This is in contrast to recent field-theoretic results. We discuss artifacts of our calculation and highlight the differences to weakly coupled systems with the help of the anisotropic speed of sound.

\end{abstract}

\maketitle


\section{Introduction}
\label{sec:intro}

\subsection{Motivation}

Chiral symmetry, an approximate symmetry of Quantum Chromodynamics (QCD), is spontaneously broken by non-perturbative effects at low energies. The order parameter, the chiral condensate, decreases smoothly through a crossover at zero baryon density and increasing temperature,  as shown by lattice QCD  \cite{Aoki_2006}. At large baryon densities, where lattice QCD is plagued by the sign problem \cite{deforcrand2010simulatingqcdfinitedensity}, a first-order transition is conceivable and predicted by many models. Chiral symmetry is also broken spontaneously at asymptotically large densities and small temperatures, by a different order parameter, the color-flavor locked Cooper pair condensate \cite{Alford:1998mk}. It has been hypothesized that the chiral condensate develops a spatial modulation and thus, besides chiral symmetry,  breaks rotational and/or translational invariance \cite{Buballa:2014tba}. At weak coupling, this can be realized through quark-hole pairing with a one-dimensional modulation whose wavenumber equals twice the quark chemical potential \cite{Deryagin:1992rw}. At asymptotic densities, however, this phase is only favored over quark-quark pairing for a very large number of colors $N_c$ \cite{Shuster:1999tn}. For intermediate densities, where QCD is strongly coupled, it is unknown from first principles whether spatially non-uniform condensates are realized. 

Here we consider a particular example of a non-uniform chiral condensate, often referred to as a chiral density wave (CDW), where the chiral condensate rotates periodically between scalar and pseudoscalar sectors with uniform amplitude. This ansatz and its variants have been studied in models based on quark degrees of freedom \cite{Nakano_2005, Nickel_2009,Carignano_2014,Adhikari_2017,Andersen_2018,Buballa_2020,Carignano_2020,PhysRevD.103.034030,Mu:2026cqr}, in nuclear matter \cite{DAUTRY1979323,PhysRevC.63.015205, PhysRevC.66.025202, Heinz_2015, Takeda:2018ldi,Pitsinigkos:2023xee,Papadopoulos:2024agt}, and in the presence of a magnetic field \cite{Frolov_2010,Ferrer:2019zfp,Ferrer:2023xvl}. 
The CDW is one example among many possible anisotropic and spatially inhomogeneous phases. Due to its relative simplicity it is useful as a first indicator towards the development of potentially more complicated structures. Spatial structures on a microscopic level in dense nuclear and quark matter may affect macroscopic properties of neutron stars, possibly aided by effects of a magnetic field or rotation. Through anisotropic transport or their rigidity, these structures may be relevant for our understanding of multi-messenger astrophysical data \cite{Mannarelli:2007bs,Knippel:2009st,Tatsumi:2014cea,Ferrer:2021vuy}.

\subsection{Approach}

Due to the non-perturbative nature of the problem, in this paper we employ the gauge-gravity correspondence (``holography'') \cite{Maldacena_1999,Gubser:1998bc,Witten:1998qj}, which provides the framework for a strong-coupling approach. Specifically, we work with the Witten-Sakai-Sugimoto (WSS) model \cite{witten1998antidesitterspacethermal,Sakai_2005, Sakai_20052}, a D4-D8-$\overline{\rm D8}$ brane setup with a field-theoretic dual particularly close to QCD, which has been used extensively to understand the phase structure of QCD-like phases, see Ref.\ \cite{Kovensky:2026zdd} for a recent review. We employ the confined background geometry of the model and work in the probe brane configuration, valid for $N_c\gg N_f$, where $N_f$ is the number of flavors. The D8- and $\overline{\rm D8}$-branes are separated asymptotically on opposite ends of a compactified extra dimension. They connect in the bulk, which corresponds to spontaneous chiral symmetry breaking in the field theory. Chiral symmetry is exact in our calculation because, for simplicity, we neglect  the pion mass. In this setup, no temperature effects are captured and chiral symmetry remains broken for all values of the baryon chemical potential.

The WSS model reproduces chiral perturbation theory at low energies, which enables us to translate the CDW ansatz used in field-theoretic approaches directly into the holographic model. More specifically, the wavenumber associated with the CDW is included in the boundary condition of a certain component of the gauge field in the bulk, and its magnitude will be computed dynamically. We use a spatially homogeneous ansatz for the gauge fields, which requires discontinuities  to generate topological baryon number through a Chern-Simons term \cite{Rozali_2008,Li:2015uea}. We build on the latest improvements of this ansatz \cite{Ecker:2025sjb} by coupling the CDW to the energetically favored configuration, where baryonic charge is concentrated in two ``layers'' in the bulk. The shape and location of these layers will be computed self-consistently in the presence of the CDW as a function of the baryon chemical potential. We restrict ourselves to isospin-symmetric nuclear matter.

\subsection{Relation to previous works}

Our work connects to, and improves on, previous field-theoretic and holographic studies. 
In the holographic context, instabilities towards spatially inhomogeneous structures have been pointed out in various models \cite{Nakamura_2010, Ooguri_2010},
and periodically modulated phases that resolve these instabilities have been constructed \cite{Donos_2011, Withers_2013, Withers_2014}. The isotropic quark-gluon plasma was argued to be unstable in an unexpectedly large region of the phase diagram in different holographic models \cite{demircik2024holographicquarkgluonplasmahomogeneous}. The CDW was constructed in the D3-D7 setup in the presence of a magnetic field \cite{Kharzeev_2011, Bu_2018}. Most relevant to our paper, the WSS model was also used to discuss instabilities and possible resulting anisotropic configurations. This was done in the presence of an axial chemical potential in the confined geometry \cite{Bayona:2011ab, Ballon-Bayona:2012qnu}
and for a vector chemical potential and a magnetic field in both confined and deconfined phases \cite{Thompson:2008qw,Rebhan:2008ur,Ooguri:2010xs,Preis:2010cq,Preis:2011sp,Fukushima:2013zga}. Nuclear matter in the pointlike approximation was shown to be unstable with respect to spatial modulations for very large chemical potentials, without constructing the resolution of this instability \cite{Chuang:2010ku}. To the best of our knowledge, here we construct for the first time a CDW in holographic nuclear matter. 

Our study also points out an artifact of the homogeneous ansatz for baryonic matter in the WSS model, previously unnoticed. The often employed configuration with a single discontinuity, for instance in Refs.\ \cite{Li:2015uea,Kovensky:2021kzl,Bartolini:2023wis} \mbox{($D^0$ configuration in the terminology of Ref.\ \cite{Ecker:2025sjb})} exhibits unphysical axial currents. This problem is absent in the two-layer solution that is trivial in the ultraviolet (UV) \cite{Ecker:2025sjb}. For the CDW, minimizing the free energy with respect to the wavevector is equivalent to requiring the longitudinal axial current to vanish. However, by constructing the CDW from the two-layer configuration, artificial currents, albeit small in a sense that we will discuss, reappear in the transverse directions. 

The field-theoretic results regarding the nuclear CDW  most relevant to our work are as follows. It was found in Ref.\ \cite{Heinz_2015} within an extended linear sigma model that the CDW is energetically favored for a large range of baryon chemical potentials. This result was refined and generalized in Ref.\ \cite{Pitsinigkos:2023xee} in a similar nucleon-meson model by taking into account nucleonic vacuum fluctuations, with the result that only certain regions in the parameter space of the model allow for a CDW solution. Moreover, where this solution is realized, a transition from the CDW back to isotropic (chirally restored) matter is found at large densities. When neutron star conditions are included, allowing for isospin-asymmetric matter, the CDW is only favored in a parameter region where the equation of state is too soft to meet astrophysical constraints on the maximum mass of the star \cite{Papadopoulos:2024agt}. Since these studies were performed using a phenomenological approach, combining large values of the coupling constants with weak-coupling approximations, our holographic study is useful as a complementary approach, less realistic with regard to low-density properties of nuclear matter, but treating strong-coupling effects reliably.

\subsection{Structure of the paper}

Our paper is organized as follows. In Sec.\ \ref{sec:chipt} we discuss the purely mesonic CDW, first in chiral perturbation theory, Sec.\ \ref{sec:axivec}, and then, after a brief introduction to our holographic model in Sec.\ \ref{sec:WSS}, in the WSS model, Sec.\ \ref{sec:CDWmes}. In Sec.\ \ref{sec:setset} we discuss the holographic CDW in a baryonic medium; by setting up our ansatz and writing down the equations of motion in Sec.\ \ref{sec:eom1}, and discussing two different branches of the CDW solution in Secs.\ \ref{CDWstable} and \ref{CDWmeta}. Our main results are presented in Sec.\ \ref{sec:prelimi}. We discuss the gauge field in the bulk in Sec.\ \ref{sec:profiles}, and the physics of the CDW in Secs.\ \ref{sec:prop} -- \ref{sec:CDWwin}, followed by an interpretation and discussion in  Sec.\ \ref{sec:disc}. We discuss the anisotropic speed of sound in Sec.\ \ref{sec:speed}, and give our conclusions in Sec.\ \ref{sec:outro}. 

\section{CDW in chiral perturbation theory and in the WSS model} \label{sec:chipt}

\subsection{Chiral perturbation theory}
\label{sec:axivec}

We start by discussing the CDW  in a purely mesonic system described by chiral perturbation theory. This section serves as an introduction to the CDW and as a benchmark for our holographic results. Throughout the paper, we shall work with two flavors, $N_f=2$, and in the chiral limit. In this case, the leading-order chiral Lagrangian is 
 \cite{GasserLeutwyler:1983CPT,Ecker:1994gg}
\begin{equation}
\label{chl}
    \mathcal{L} = \frac{f_\pi^2}{4} \mathrm{Tr}[D_\mu \Sigma^\dag D^\mu \Sigma]\, ,
\end{equation}
where $f_\pi$ is the pion decay constant. The SU(2) chiral field $\Sigma$ can be parameterized by the three pion degrees of freedom, 
\begin{equation}
\label{chiralptfield}
    \Sigma  = \frac{\sigma \mathbb{1} + i\pi_a \tau_a}{f_\pi} \, ,
\end{equation}
with the Pauli matrices $\tau_a$, $a = 1,2,3$, and 
$\sigma^2 + \pi_a \pi_a= f_\pi^2 $. We include sources $R^\mu$ and $L^\mu$ for the right- and left-handed currents in the covariant derivative, 
\begin{equation}
    D^\mu \Sigma \equiv \partial^\mu \Sigma - i(R^\mu \Sigma - \Sigma L^\mu) \, . 
\end{equation}
Writing these sources as $L_\mu = \lambda_\mu^a \tau_a$, $R_\mu = \rho_\mu^a \tau_a$, we can compute the currents from 
\begin{equation}
    J^\mu_{L,a}  = \left.\frac{\partial \mathcal{L}}{\partial \lambda_\mu^a} \right|_{\lambda_\mu^a= \rho_\mu^a = 0}\,, \qquad J^\mu_{R,a}  = \left.\frac{\partial \mathcal{L}}{\partial \rho_\mu^a} \right|_{\lambda_\mu^a= \rho_\mu^a = 0} \, ,
\end{equation}
which yields the vector and axial currents 
\begin{subequations}
\bea
J^\mu_{V,a} &=& J^\mu_{R,a} + J^\mu_{L,a} = 2\epsilon_{abc}\pi_b\partial^\mu \pi_c \, , \label{JV} \\[2ex]
J^\mu_{A,a} &=& J^\mu_{R,a} - J^\mu_{L,a} = 2(\pi_a \partial^\mu \sigma - \sigma \partial^\mu \pi_a) \, . \label{JA0}
\eea
\end{subequations}
To introduce the CDW we set the charged pion fields to zero, $\pi_1=\pi_2=0$. In this case, the only nontrivial equation of motion (in the absence of sources) is 
\be\label{EomChi}
\sigma^2\Box\pi_3 +\pi_3\partial_\mu\pi_3\partial^\mu \pi_3 = 0 \, , 
\ee
which is solved by the CDW
\bea \label{CDW0}
\sigma = f_\pi \cos(2\vec{q}\cdot \vec{x}) \, , \qquad  \pi_3 = f_\pi \sin(2\vec{q}\cdot \vec{x}) \, .
\eea 
We align the 3-direction with the CDW wavevector such that $\vec{q} = (0, 0, q)$. All components of the vector current (\ref{JV}) are zero. The axial current (\ref{JA0}) has a nonzero component in the 3-direction in flavor space and in the direction of the CDW wavevector,
\bea
\label{currentchi}
    J^3_{A,3} = 4f_\pi^2 q \, .
\eea
The classical free energy density is computed from $\Omega = -{\cal L}$ and reads for the CDW configuration 
\begin{equation}
\label{freefr}
    \Omega = 2 f_{\pi}^2 q^2.
\end{equation}
In this simple setup the CDW is -- obviously -- not the energetically favored configuration. For any nonzero $q$ the free energy is larger than that of the vacuum, $\pi_3=0$, which trivially satisfies Eq.\ (\ref{EomChi}) and which has $\Omega=0$. In other words, the system does not create a current spontaneously. The presence of nucleons may change this. In this case, the axial current from the (neutral) pions can be canceled by a counter-propagating current of the nucleons \cite{Pitsinigkos:2023xee,Papadopoulos:2024agt}. This cancellation is nothing but the requirement that the free energy density be stationary with respect to the source of the axial current $q$. This idea will be borne out in our holographic calculation.

\subsection{WSS model}\label{sec:WSS}

In our holographic setup we consider a U(2) gauge theory on the connected D8- and $\overline{\rm D8}$-branes (``flavor branes''). The background geometry is fixed and corresponds to the confined phase of the field theory. The flavor branes, which account for right- and left-handed fermions, are separated asymptotically in a compactified dimension. We choose this separation to be antipodal, as in the original version of the model \cite{Sakai_2005, Sakai_20052}. In this version, the embedding of the flavor branes is fixed (for non-antipodal separation the embedding has to be computed dynamically). Following Refs.\  \cite{Kovensky:2021ddl,Kovensky:2023mye,Kovensky:2026zdd}, we write the gauge field action as 
\begin{equation}\label{S}
    S = N_f\mathcal{N}\frac{V}{T} \int_{\ukk}^{\infty} d u \ \cal{L} \, ,
\end{equation}
where we have assumed all gauge fields to depend only on the holographic coordinate $u\in[u_{\rm KK},\infty]$ and thus have performed the trivial integral over four-dimensional Euclidean spacetime. Omitting spatial dependence is consistent with the CDW despite the $\vec{x}$-dependence in the ansatz (\ref{CDW0}), as we shall explain in the following subsection.  The three-volume is denoted by $V$, $T$ is the temperature, which only appears in the prefactor, and we have used the abbreviation 
\begin{equation}
   \mathcal{N} \equiv  \frac{N_c \Mkk^4 \lambda_0^3}{6\pi^2} \, ,  \qquad  \lambda_0 = \frac{\lambda}{4\pi} \,  ,
\end{equation}
where $\lambda$ is the 't Hooft coupling, and the Kaluza-Klein mass $M_{\rm KK}$ is the inverse radius of the compact extra dimension of the background geometry. Our classical gravity approximation is valid in the strong-coupling limit $\lambda\to\infty$. The integration in Eq.\  (\ref{S}) is over one half of the connected flavor branes, a factor 2 due to the contribution of the other half is absorbed in the factor ${\cal N}$. We work with dimensionless quantities in which 
\be \label{ukk}
u_{\rm KK}=\frac{4}{9} \, .
\ee
 In the gauge fields, we separate the U(1) part from the SU(2) part by denoting 
\be
A_M(u) = \hat{A}_M(u)\mathbb{1} + A_M^a(u) \tau_a \, , 
\ee
where $M=u,0,1,2,3$. Throughout the paper we will work in the gauge $A_u=0$. We work in the Yang-Mills approximation and include the Chern-Simons term, which  accounts for baryonic matter, such that the Lagrangian can be written as
\be
{\cal L} = {\cal L}_{\rm YM} + {\cal L}_{\rm CS} \, , 
\ee
where 
\cite{Kovensky:2023mye}
\begin{subequations} \label{lagrangegeneral}
\bea
\mathcal{L}_{\rm YM} & = &\frac{u^{5/2}\sqrt{f}}{2} \left\{- \hat{A}_0'^2 - (A_0^a)' (A_0^a)'  + \frac{1}{\lambda_0^2}\left[\hat{A}_i' \hat{A}_i' + (A_i^a)' (A_i^a)'\right]\right\} \non[2ex]
&& + 
\frac{2}{u^{1/2}\sqrt{f}}\left[A_0^a A_i^b (A_0^b A_i^a - A_0^a A_i^b) + \frac{1}{2\lambda_0^2}A_i^a A^b_j(A_i^a A_j^b - A_j^a A_i^b)\right] \\[2ex]
{\cal L}_{\rm CS} &=&  \frac{1}{\lambda_0^2} \epsilon_{ijk}\epsilon^{abc}\left[\hat{A}_0(A_i^a A_j^b A_k^c)' - 3\hat{A}_i(A_0^a A_j^b A_k^c)'\right] \, ,
\eea
\end{subequations}
with  
\be
f(u) = 1 - \frac{\ukk^3}{u^3} \, ,  
\ee
which originates from the background metric. The equations of motion are
\begin{subequations}\label{eoms}
\begin{align}
(u^{5/2}\sqrt{f}\hat{A}_0')' & = -\frac{1}{\lambda_0^2}\epsilon_{ijk}\epsilon^{abc}(A_i^a A_j^b A_k^c)'\, ,\\[2ex] 
\left[u^{5/2}\sqrt{f}(A_0^a)'\right]'  & =  - \frac{4}{u^{1/2}\sqrt{f}} A_i^b(A_0^b A_i^a - A_0^a A_i^b) - \frac{3}{\lambda_0^2}\epsilon_{ijk}\epsilon^{abc}\hat{A}_i'A_j^b A_k^c\, ,\\[2ex] 
(u^{5/2}\sqrt{f} \hat{A}_i')' & = -3 \epsilon_{ijk}\epsilon^{abc}(A_j^a A_k^b  A_0^c)'\, ,\\[2ex] 
\label{eom4}
\left[u^{5/2}\sqrt{f}(A_i^a)'\right]'  & = \frac{4 \lambda_0^2}{u^{1/2}\sqrt{f}}\left[-A_0^b \left(A_0^b A_i^a - A_0^a A_i^b\right) + \frac{1}{\lambda_0^2}A_j^b\left(A_i^a A_j^b - A_j^a A_i^b\right)\right] - 3\epsilon_{ijk}\epsilon^{abc}\left(\hat{A}_0'A_j^b - 2 \hat
{A}_j' A_0^b\right)A_k^c\, .
\end{align}
\end{subequations}
It is convenient to introduce an alternative holographic coordinate $z$ by 
\begin{equation} \label{uz}
    u^3 = \ukk^3 + z^2\ukk \, ,
\end{equation}
where $z=\pm\infty$ corresponds to the UV boundary of the left-(right-)handed flavor branes and $z=0$ is the tip of the connected branes at $u=u_{\rm KK}$. We will use both coordinates $u$ and $z$ in the following, switching between them depending on which coordinate is more convenient for a certain derivation or argument.  

We compute the free energy density from the on-shell action, 
\be \label{OmTV}
\Omega = \frac{T}{V} S = N_f{\cal N}\bar{\Omega} \, ,
\ee
where the dimensionless free energy density is 
\be\label{OmBar}
\bar{\Omega} = \int_{\ukk}^{\infty} d u \ {\cal L} \, .
\ee
The equations of this subsection provide our general setup. We will now use this setup to include the CDW, first in a purely mesonic system, and then turn to our main calculation, where also baryonic matter is taken into account.

\subsection{Holographic mesonic CDW}\label{sec:CDWmes}

In the WSS model, the chiral field is given by the holonomy \cite{Sakai_2005}
\begin{equation}
    \Sigma = {\cal P} \exp \left(-i\int_{-\infty}^{\infty} dz \, A_z\right) \, .
\end{equation}
Since we work in the gauge $A_z=0$ it appears that our chiral field is trivial. However, as discussed in previous studies \cite{Aharony:2007uu,Rebhan:2008ur,Kovensky:2023mye}, we may apply a chiral rotation
\begin{equation}
    \Sigma' = g_R \Sigma g_L^\dag \, , \qquad  g_{L/R} \in {\rm SU(2)} \, , 
\end{equation}
such that the new chiral field is trivial, $\Sigma' = \mathbb{1}$. This can be achieved with the choice $g^2=\Sigma$, where  $g\equiv g_L = g_R^\dag$ (in the presence of a pion mass, a different choice is more convenient \cite{Kovensky:2023mye}). 

The CDW ansatz (\ref{CDW0}) can be written in terms of the chiral field as 
\begin{equation}
\label{pioon}
    \Sigma = e^{2i \vec{q} \cdot \vec{x} \tau_3} \, ,
\end{equation}
such that 
\be
g_{L/R} =  e^{\pm i \vec{q} \cdot \vec{x} \tau_3} \, .
\ee
This transformation induces a nonzero boundary condition for the non-abelian gauge field  \cite{Sakai_2005, Rebhan:2008ur},
\begin{equation}
\label{bound}
    A_i(z=\pm \infty) = \frac{i}{M_{\rm KK}} g_{L/R}\partial_i g_{L/R}^\dag = \pm \frac{q_i\tau_3}{M_{\rm KK}}   \, .
\end{equation}
Here, the spatial derivative is taken with respect to the dimensionful coordinate, hence the division by $M_{\rm KK}$ to obtain the dimensionless gauge field. Again aligning the 3-direction with $\vec{q}$, we write for notational convenience   
\be
A_3^3(z) = - \frac{\lambda_0}{2}\eta(z) \, , 
\ee
with the boundary conditions
\begin{equation} \label{abound}
\eta(z=\pm \infty) = \pm \bar{q} \, , 
\end{equation}
where 
\be\label{qqbar}
\bar{q} = -\frac{2q}{\lambda_0M_{\rm KK}} 
\ee
is the dimensionless CDW wavenumber. 
The constant factor (including the sign) between $A_3^3(z)$ and $\eta(z)$ is chosen to match the convention of previous works, where it has been used for (isotropic) nuclear matter, see also Eq.\ (\ref{Aai}) in the next section. 

Let us first check that we reproduce the result of chiral perturbation theory from Sec.\ \ref{sec:axivec}. To this end, we may set all gauge field components to zero except for $A^3_3(z)$. This satisfies the equations of motion (\ref{eoms}) trivially except for one nontrivial component of Eq.\ (\ref{eom4}) which, together with the boundary conditions (\ref{abound}), has the simple solution
\begin{equation}
  \eta(z) =  \frac{2\bar{q}}{\pi}\arctan{\frac{z}{\ukk}}\, .
\end{equation}
 In the purely mesonic system, the Chern-Simons term does not contribute to the action, and we have  
\be\label{OmZ}
\bar{\Omega} =\frac{1}{2}\int_{-\infty}^{\infty} d z\,   {\cal L} \, ,
\ee
with 
\begin{equation}
\label{lagrangemesonic}
    \mathcal{L} = \frac{3 \ukk^{1/2} \left(\ukk^{2}+ z^2\right)}{16} (\partial_z \eta)^2\, .
\end{equation}
[This is the Lagrangian (\ref{lagrangegeneral}) including the Jacobian from changing the integration variable from $u$ to $z$.]
Following the usual gauge-gravity  dictionary, we define the dimensionless left- and right-handed currents (in the spatial and flavor 3-directions) by  
\begin{equation}\label{JRL}
    \bar{J}_{L/R,3}^3 = \mp \frac{1}{2} \left.\frac{\partial \mathcal{L}}{\partial (\partial_z \eta)} \right|_{z =  \pm \infty} = \mp\frac{1}{2}\pi_\eta(\pm\infty) = \mp \frac{3 \ukk^{3/2} \bar{q}}{8 \pi} \, ,
\end{equation}
where $\pi_\eta(z)$ is the conjugate momentum associated to the field $\eta(z)$. 
This leads to a vanishing vector current, and the axial current becomes
\begin{equation} \label{JA}
    \bar{J}_{A,3}^3 = 
    \bar{J}_{R,3}^3 - \bar{J}_{L,3}^3 = \frac{3\ukk^{3/2} \bar{q}}{4 \pi} \, .
\end{equation}
Reinstating all factors, the dimensionful current is
\bea \label{Jmeson}
    J_{A,3}^3= -\frac{N_f N_c \lambda_0^2 \Mkk^3 }{3 \pi^2} \bar{J}_{A,3}^3= 4 f_{\pi}^2 q \, ,
\eea
where we have used $N_f=2$, Eq.\ (\ref{ukk}) and the expression for the pion decay constant in terms of the holographic model parameters \cite{Sakai_2005}
\be
f_{\pi}^2 = \frac{2 N_c \lambda_0 \Mkk^2}{27 \pi^3}\, .
\ee
Moreover, from Eqs.\ (\ref{OmZ}) and (\ref{lagrangemesonic}) we can compute the dimensionless free energy 
\be
\bar{\Omega} = \frac{3\ukk^{3/2}\bar{q}^2}{8\pi} \, . 
\ee
As a consistency check, we confirm that the current is obtained by taking the derivative with respect to the corresponding source,
\be
\bar{J}_{A,3}^3 = \frac{\partial \bar{\Omega}}{\partial \bar{q}} \, .
\ee
Finally, with Eq.\ (\ref{OmTV}) the dimensionful free energy is 
\begin{equation} \label{OmMes}
    \Omega =  2 f_\pi^2 q^2 \, .
\end{equation}
Both current (\ref{Jmeson}) and free energy (\ref{OmMes}) are in exact agreement with chiral perturbation theory, see Eqs.\ (\ref{currentchi}) and (\ref{freefr}). This is expected since we know that chiral perturbation theory is recovered from the WSS model \cite{Sakai_2005}. Nevertheless, it is reassuring that in the purely mesonic case our holographic model describes the CDW correctly. Based on this foundation and using the conventions and notation established here,  we may now include baryonic matter. 

\section{Holographic nuclear CDW}
\label{sec:setset}

\subsection{Ansatz and equations of motion}\label{sec:eom1}

We implement baryonic matter by following the approach of Refs.\ \cite{Rozali_2008,Li:2015uea,Kovensky:2021ddl,Kovensky:2023mye}. The only nonzero gauge fields we consider are the temporal abelian component $\hat{A}_0(u)$ and the non-abelian spatial components, which we write as
(no summation over $i$) 
\begin{equation} \label{Aai}
    A_i^a(u) = - \frac{\lambda_0}{2} h_i(u) \delta_i^a \, , 
\end{equation}
with functions $h_1(u), h_2(u),h_3(u)$ which need to be determined from the equations of motion. Setting the off-diagonal components $i\neq a$, as well as spatial abelian and temporal non-abelian components to zero is consistent with the general equations of motion (\ref{eoms}). In isotropic nuclear matter, $h_1=h_2=h_3$, while in our case an anisotropy is induced by the CDW. Different functions $h_1$, $h_2$, $h_3$ were also taken into account in the presence of an isospin chemical potential \cite{Kovensky:2023mye}. In that case, due to the locking of spatial and flavor directions, the ansatz necessarily induces a spatial anisotropy and isospin-asymmetric nuclear matter is continuously connected to a configuration describing rho meson condensation. Here we do not include an isospin chemical potential. 

Within our ansatz, the Lagrangian takes the form
\begin{equation}
\label{lagran}
    \mathcal{L} = \frac{u^{5/2}}{2\sqrt{f}}\big(g_1 + g_2 -f \hat{A}_0'^2\big) - \frac{3\lambda_0}{4}\hat{A}_0(h_1 h_2 h_3)' \, ,
\end{equation}
where we have abbreviated
\begin{equation}
g_1 = \frac{f}{4}(h_1'^2 + h_2'^2+ h_3'^2) \, , \qquad  g_2 = \frac{\lambda_0^2}{4 u^3}(h_1^2h_2^2 + h_1^2h_3^2 + h_2^2 h_3^2)\, .
\end{equation}
We obtain the conjugate momenta 
\begin{subequations}
\bea
    \pi_{\hat{A}_0} &=& \frac{\partial {\cal L}}{\partial \hat{A}_0'} = - u^{5/2}\sqrt{f}\hat{A}_0' \, , \\[2ex]
\pi_{h_i} &=& \frac{\partial {\cal L}}{\partial h_i'} = \frac{u^{5/2}\sqrt{f}}{4}h_i' - \frac{3\lambda_0}{4}\hat{A}_0h_j h_k \, , \label{pih}
\eea
\end{subequations}
and the respective equations of motion
\begin{subequations}
\bea
\label{eomA}
u^{5/2}\sqrt{f}\hat{A}_0' &=& \bar{n}_{B}Q \, , \\[2ex]
(u^{5/2}\sqrt{f}h_i')' &=& \frac{\lambda_0^2}{u^{1/2}\sqrt{f}}h_i(h_j^2 + h_k^2) + \frac{3 \lambda_0 \nbq}{u^{5/2}\sqrt{f}}h_jh_k \, . \label{eomh}
\eea
\end{subequations}
In Eqs.\ (\ref{pih}) and (\ref{eomh}), $i,j,k\in \{1,2,3\}$ are distinct. We have introduced the dimensionless baryon number density
\be \label{nB}
\bar{n}_B = \frac{3\lambda_0}{4} \int_{\ukk}^\infty du\, (h_1h_2h_3)' \, , 
\ee
related to its dimensionful counterpart by 
\be\label{nBnBbar}
n_B = \frac{\lambda_0^2M_{\rm KK}^3}{3\pi^2}\bar{n}_B \, ,
\ee
and the function 
\be
Q(u) = \frac{3\lambda_0}{4\bar{n}_B} \int_{\ukk}^u dv\, (h_1h_2h_3)' \, ,
\ee
such that $Q(\infty)=1$. 
For isotropic baryonic matter, the functions $h_i(u)$ vanish at the UV boundary $u=\infty$. From the previous subsection we know, however, that the CDW requires a nonzero boundary value of $A^3_3(u)$. To implement the CDW in nuclear matter we therefore write 
\begin{equation}
    h(u)\equiv h_1(u) = h_2(u) \, , \qquad h_3(u) = h(u) + \eta(u) \, , \label{hh12}
\end{equation}
and the UV boundary conditions are 
\begin{equation} \label{boundd}
      h(\infty) = 0 \, , \qquad  \eta(\infty) = \bar{q} \, , \qquad \hat{A}_0(\infty) = \bar{\mu}_{B} \, .
\end{equation}
Here we have included the abelian gauge potential whose boundary value is given by the dimensionless baryon chemical potential $\bar{\mu}_B$, related to its dimensionful version by 
\be\label{muBbar}
\mu_B  = N_c \lambda_0 M_{\rm KK} \bar{\mu}_B  \,. 
\ee
Later, when we present results in physical units, this relation will be used with $N_c=3$. 
The reason for splitting the function $h_3(u)$ as in Eq.\ (\ref{hh12}) is that in the absence of baryons, $h(u)=0$, we directly recover the purely mesonic case of Sec.~\ref{sec:CDWmes}. From a mathematical point of view, this split is not necessary, we can equally well work with the functions $h(u)$ and $h_3(u)$. The equations of motion (\ref{eomh})  now simplify to
\begin{subequations}
\label{eomeom}
\bea
(u^{5/2}\sqrt{f}h')' &=& \frac{\lambda_0^2}{u^{1/2}\sqrt{f}} h[h^2 + (h+\eta)^2] + \frac{3 \lambda_0 \nbq}{u^{5/2}\sqrt{f}}h (h + \eta) \, , \\[2ex]
(u^{5/2}\sqrt{f}\eta')' &=& - \frac{\lambda_0^2}{u^{1/2}\sqrt{f}} h \eta^2 - \frac{3 \lambda_0 \nbq}{u^{5/2}\sqrt{f}}h \eta \, .
\eea
\end{subequations}

\subsection{CDW solution (stable branch)}
\label{CDWstable}

\begin{figure} [t]
\begin{center}
\includegraphics[width=0.6\textwidth]{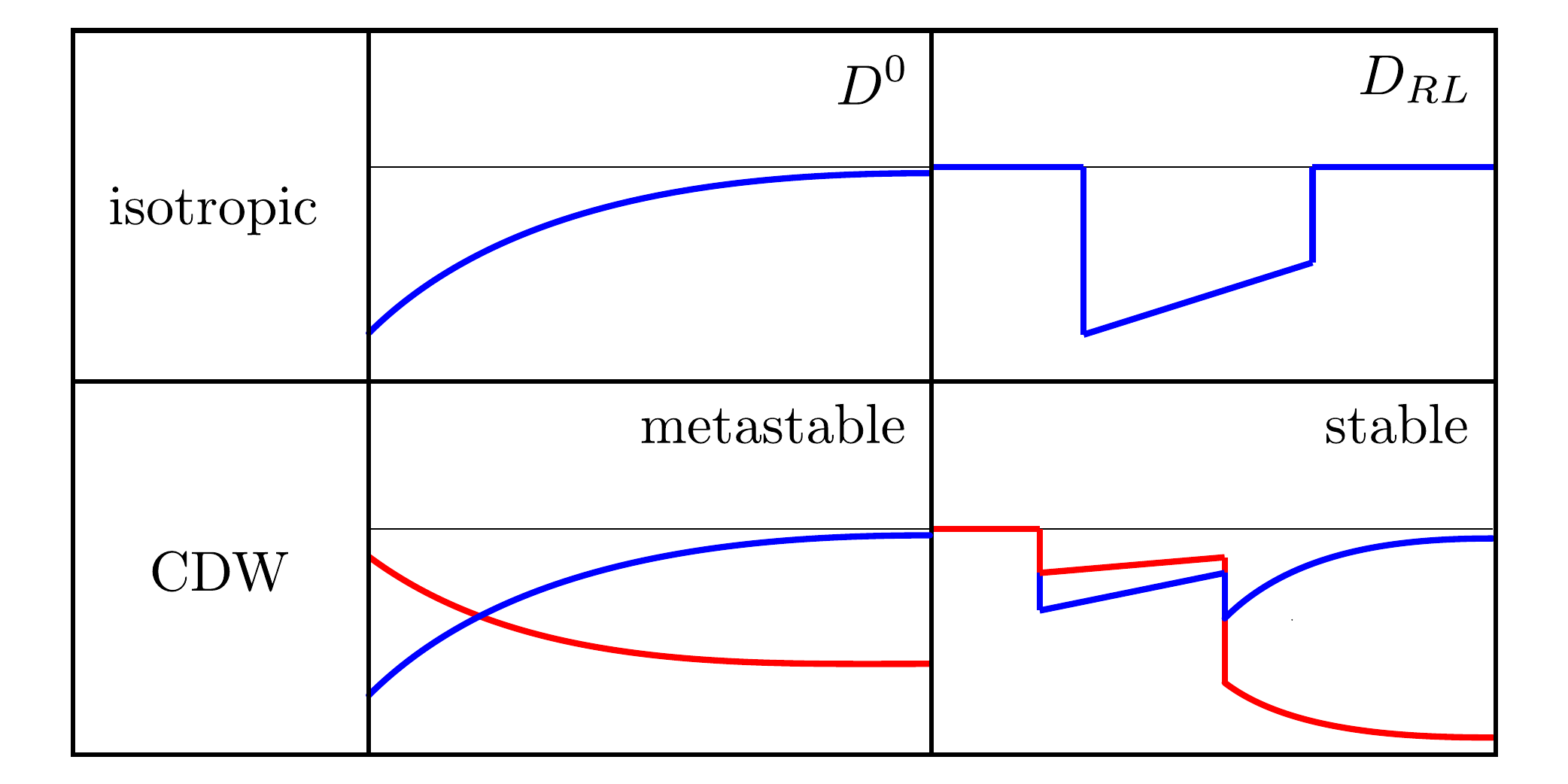}
\caption{Schematic view of the relevant isotropic configurations (top row) and the CDW solutions found  in this paper (bottom row). In each panel, the horizontal axis is the holographic coordinate $z$, for one half of the connected flavor branes, while the vertical axis shows the functions $h(z)$ (blue) and $\eta(z)$ (red) that determine the non-abelian spatial components of the gauge fields. The boundary value $\bar{q}=\eta(\infty)$ is determined such that the baryonic (blue) and mesonic (red) contributions to the axial current cancel each other.} 
\label{fig:schematic}
\end{center}
\end{figure}

Before constructing the nuclear CDW solution explicitly, we briefly recapitulate the main isotropic configurations for nuclear matter within our spatially homogeneous ansatz. In that case, $h(u)\equiv h_1(u)=h_2(u)=h_3(u)$. To generate nonzero baryon density (\ref{nB}), the function $h(u)$ must be discontinuous. (Instanton solutions that do have a spatial dependence create this topological baryon number through smooth gauge fields, no discontinuity is needed then.) In many applications \cite{Li:2015uea,Kovensky:2021ddl,Kovensky:2021kzl,Bartolini:2022gdf,Kovensky:2023mye,Bartolini:2023wis}, this discontinuity is fixed to sit at the tip of the connected flavor branes and baryon number is given by the size of the jump. This configuration was termed $D^0$ in Ref.\ \cite{Ecker:2025sjb}, the superscript referring to the $z=0$ location of the discontinuity. In this reference, configurations with up to 4 discontinuities (2 on each half of the branes)  at dynamically determined locations were systematically studied. It was found that the energetically favored configuration compatible with the equations of motion has a block-like structure, where the function $h(u)$ is trivially zero in the infrared (IR) and the UV. It is nonzero only in an intermediate domain whose size and location depend on the density and at whose boundaries $h(u)$ is discontinuous. This configuration was termed $D_{RL}$ because at the first discontinuity the gauge field is nontrivial only to the ``right'' (towards the UV) and at the second discontinuity only to the ``left'' (towards the IR). These blocks can be viewed as approximations to instanton layers in the bulk that move towards the UV as the density is increased \cite{Preis:2016fsp}. Both $D^0$ and $D_{RL}$ configurations are shown schematically in the top row of Fig.\ \ref{fig:schematic}. 

Since we are interested in the (in-)stability of isotropic nuclear matter towards the formation of a CDW, we start from the $D_{RL}$ configuration and ask whether including the CDW can further lower its free energy. As we shall see, the solutions thus obtained will naturally lead us to include also a CDW solution resembling the isotropic $D^0$ configuration. This version of the CDW will turn out to be metastable at best and will be discussed in the next subsection. Both CDW configurations considered in this paper are shown schematically in the bottom row of Fig.\ \ref{fig:schematic}. Here we start with the CDW solution built with 2 discontinuities of the function $h(u)$ at yet unknown locations $u_1,u_2\in [\ukk,\infty]$. We assume the function $\eta(u)$ to have discontinuities at the same locations and denote the values of $h(u)$ and $\eta(u)$ just below and just above the discontinuities by
\be
h_{i\pm}\equiv h(u_i^\pm) \, , \qquad \eta_{i\pm}\equiv \eta(u_i^\pm) \, , 
\ee
where $i=1,2$.  Similarly, we abbreviate the derivatives at the discontinuities by
\be
h_{i\pm}'\equiv h'(u_i^\pm) \, , \qquad \eta_{i\pm}'\equiv \eta'(u_i^\pm) \, .
\ee
Since $\eta(u)$ is nonzero at the holographic boundary we must allow this function to be nonzero (and non-constant) in the  entire UV segment $[u_2,\infty]$. As a consequence, due to the coupling via the equation of motion, $h(u)$ must also be allowed to be nonzero in that segment, in contrast to the isotropic $D_{RL}$ configuration. As in the isotropic case \cite{Ecker:2025sjb} we find that our system can be solved by keeping the gauge potential $\hat{A}_0$ continuous, i.e., 
\be \label{Acont}
\hat{A}_0(u_i^+) = \hat{A}_0(u_i^-) \, .
\ee
We are looking for the stationary points of the free energy density (\ref{OmBar}),
\be
\frac{\partial \bar{\Omega}}{\partial h_{i\pm}} = \frac{\partial \bar{\Omega}}{\partial \eta_{i\pm}} = \frac{\partial \bar{\Omega}}{\partial \bar{q}} = \frac{\partial \bar{\Omega}}{\partial u_i} = 0 \, .
\ee
For $x=h_{i\pm}, \eta_{i\pm}, \bar{q}$ the derivatives can be written  in terms of the conjugate momenta as  
\bea \label{dOmdx}
    \frac{\partial \bar{\Omega}}{\partial x}  & = & -\sum_{e=\pm}e\sum_{i=1,2} \left\{[2\pi_{h}(u_i^e) + \pi_{h_3}(u_i^e)]\frac{\partial h_{ie}}{\partial x}
  +  \pi_{h_3}(u_{i}^e) \frac{\partial \eta_{ie}}{\partial x}\right\}+ \pi_{h_{3}}(\infty) \frac{\partial \bar{q}}{\partial x} + \pi_{\hat{A}_0}(\infty) \frac{\partial \bar{\mu}_{B}}{\partial x} \, ,
\eea
where we have used the equations of motion and defined $\pi_h\equiv \pi_{h_1}=\pi_{h_2}$. The derivatives with respect to $u_1$ and $u_2$  have to be done separately since these parameters appear in the integration limits, 
\bea\label{dOmdui}
    \frac{\partial \bar{\Omega}}{\partial u_i} &=& \sum_{e=\pm}e\left(\pi_{\hat{A}_0} \hat{A}_0' + 2\pi_h h' + \pi_{h_3} h_3' - {\cal L}\right)_{u_i^e} 
    = \frac{u_i^{5/2}}{2\sqrt{f(u_i)}}\sum_{e=\pm} e \left[\frac{f}{4}(2h'^2 + h_3'^2) - \frac{\lambda_0^2}{4 u^3}(h^4 + 2h^2 h_3^2) - f\hat{A}_0'^2\right]_{u_i^e}  \, . \hspace{0.3cm}
\eea
We have written Eq.\ (\ref{dOmdx}) in a form that can also be used for $x=\bar{\mu}_B$, which yields, as a consistency check, the usual thermodynamic condition
\begin{equation}
\frac{\partial \bar{\Omega}}{\partial \bar{\mu}_{B}} = \pi_{\hat{A}_0}(\infty) = - \bar{n}_{B} \, .
\end{equation}
The derivatives with respect to $h_{i\pm}$ and $\eta_{i\pm}$ yield the 8 conditions $\pi_h(u_i^\pm)=\pi_{h_3}(u_i^\pm)=0$, which read 
\begin{subequations} \label{cond8}
\bea \label{ui51}
u_i^{5/2}\sqrt{f(u_i)}\,h'_{i\pm}&=&3\lambda_0\hat{A}_0(u_i)h_{i\pm}(h_{i\pm}+\eta_{i\pm}) \, , \\[2ex]
\label{ui52}
u_i^{5/2}\sqrt{f(u_i)}\,(h'_{i\pm}+\eta'_{i\pm})&=&3\lambda_0\hat{A}_0(u_i)h_{i\pm}^2
\, .
\eea
\end{subequations}
We shall consider configurations where both $h(u)$ and $\eta(u)$  are zero in the IR segment $[\ukk,u_1]$. This is consistent with the stationarity conditions and reproduces the behavior of the isotropic $D_{RL}$ solution. In the isotropic case, allowing $h(u)$ to be nontrivial in the IR segment does not yield a phase energetically favored over the $D_{RL}$ configuration \cite{Ecker:2025sjb}. It is conceivable, however, that nonzero $h(u)$ and $\eta(u)$ in the IR further reduce the free energy of the CDW.  Since we shall see that the CDW solution we construct with a trivial IR segment is already favored over the isotropic solution, our main conclusions will not be changed by allowing for this additional degree of freedom.   Hence we set $h_{1-}=\eta_{1-}=h_{1-}'=\eta_{1-}'=0$. This satisfies 2 conditions in Eq.\ (\ref{cond8}) trivially. The remaining 6 conditions, together with the 2 stationarity equations with respect to $u_i$ can be brought into the form  
\begin{subequations}\label{condition12}
\bea \label{condition1}
h_{1+}' &=& \frac{\lambda_0 h_{1+}(h_{1+}+\eta_{1+})}{u_1^{3/2}\sqrt{f(u_1)}}\, , \qquad  h_{2\pm}' = \frac{\lambda_0 h_{2\pm}(h_{2\pm}+\eta_{2\pm})}{u_2^{3/2}\sqrt{f(u_2)}}\, , \\[2ex]
\label{condition2}
\eta_{1+}' &=& - \frac{\lambda_0 h_{1+}\eta_{1+}}{u_1^{3/2}\sqrt{f(u_1)}} \, , \qquad  \eta_{2\pm}' = - \frac{\lambda_0 h_{2\pm}\eta_{2\pm}}{u_2^{3/2}\sqrt{f(u_2)}}\, , 
\eea
\end{subequations}
and
\bea
\hat{A}_0(u_1) &=& \frac{u_1}{3}\, , \qquad  \hat{A}_0(u_2) = \frac{u_2}{3}\, .
\eea
We also see from Eq.\ (\ref{dOmdx}) that stationarity with respect to $\bar{q}$ implies $\pi_{h_{3}}(\infty)=0$.  Following the definitions (\ref{JRL}) and (\ref{JA}), this is equivalent to the condition that the axial current $\bar{J}_{A,3}^3$ vanish. Using the equation of motion (\ref{eomh}), we can write this condition as 
  \begin{equation}
    \label{extreme1}
       0= \bar{J}_{A,3}^3  = \pi_{h_3}(\infty) = \frac{u_2^{5/2}\sqrt{f(u_2)}(h_{2+}' + \eta_{2+}')}{4} + \frac{\lambda_0^2}{4} \int_{u_2}^{\infty} \frac{du \, h^2}{u^{1/2}\sqrt{f}} \left[2  (h + \eta) + \frac{3 \nbq}{\lambda_0 u^2}\right] \, .
    \end{equation}
The final condition needed for a closed system of equations comes from continuity of $\hat{A}_0$ (\ref{Acont}), 
\begin{equation} \label{oldA}
\frac{u_2}{3} - \frac{u_1}{3} = \int_{u_1}^{u_2} du \ \frac{\nbq}{u^{5/2}\sqrt{f}}\, .
\end{equation}
In these equations, within our ansatz of a block-like structure with trivial IR segment, the baryon density (\ref{nB}) is  
\bea \label{nBCDW}
\bar{n}_B &=&     \frac{3\lambda_0}{4}\left[h_{2-}^2(h_{2-}+\eta_{2-})-h_{2+}^2(h_{2+}+\eta_{2+})-h_{1+}^2(h_{1+}+\eta_{1+})\right] \, , 
\eea
and
\bea \label{nBQRL}
\bar{n}_B Q  &=& \frac{3\lambda_0}{4}\Big\{h^2(h+\eta)+\Theta(u-u_2)[h_{2-}^2(h_{2-}+\eta_{2-})-h_{2+}^2(h_{2+}+\eta_{2+})] -\Theta(u-u_1)h_{1+}^2(h_{1+}+\eta_{1+})\Big\} \, .
\eea
The axial currents transverse to the CDW wavevector can be written as 
\bea
\label{unphys}
\bar{J}_{A,1}^1 = \bar{J}_{A,2}^2 &=& \pi_{h}(\infty) = \frac{u_2^{5/2}\sqrt{f(u_2)}h_{2+}'}{4} + \frac{\lambda_0^2}{4}\int_{u_2}^{\infty} \frac{du\,   h}{u^{1/2}\sqrt{f}}\left[h^2 + (h + \eta)^2  + \frac{3(h+\eta) \nbq}{\lambda_0 u^2}\right] \, .
\eea
In the isotropic $D_{RL}$ phase, these currents vanish, as they should,  due to the trivial UV segment $[u_2,\infty]$. A single baryon does have a nonvanishing  axial current as computed for instance in the Skyrme model \cite{Adkins:1983ya}, which employs  a similar instantonic picture of the baryon as the WSS model. However, we do not expect a many-baryon system to be polarized without any external fields, hence the vanishing currents in the $D_{RL}$ phase meet the physical expectation. 
We have checked that in the isotropic $D^0$ phase, the axial currents (\ref{extreme1}) and (\ref{unphys}) do {\it not} vanish. This is an artifact previously unnoticed in the literature. In particular, it was not highlighted in our previous work \cite{Ecker:2025sjb} that the $D_{RL}$ configuration does not only give an energetically favored nuclear matter phase, it also cures the problem of the artificial currents in the $D^0$ phase. (Perhaps the absence of the currents and thus the absence of a kinetic energy contribution is the main reason that the $D_{RL}$ phase is favored.) 

In the presence of a CDW the UV segment once again contains nontrivial gauge fields and the question arises whether they fall off sufficiently fast to prevent the existence of axial currents. Firstly, the net current  longitudinal  to the wavevector $\vec{q}$ vanishes by construction, due to the stationarity condition (\ref{extreme1}) with respect to the corresponding source $\bar{q}$. 
Secondly, however,  as we shall see in our numerical results in Sec.\ \ref{sec:prelimi}, within the present ansatz it is unavoidable to reintroduce artificial currents in the other directions (\ref{unphys}), albeit in a milder form than in the $D^0$ phase. This can be understood as follows: To satisfy condition (\ref{extreme1}) the asymptotic behaviors of $h(u)$ and $\eta(u)$ must be such that their contributions to the current $\bar{J}_{A,3}^3$ cancel each other. Unless they are both zero, this means the contribution from $h(u)$ must be nonzero, which, in turn, is the only contribution to the transverse currents $\bar{J}_{A,1}^1 = \bar{J}_{A,2}^2$. One might argue that this problem can be avoided altogether with the choice $h(u)=0$ and a constant $\eta(u)=\bar{q}$ for all $u\in [u_2,\infty]$. This is indeed a valid solution for the stationarity conditions, but it renders the free energy independent of $\bar{q}$. It thus appears physically indistinguishable from an isotropic phase and plays no role for our main purpose.

Finally,  we need the baryon chemical potential, which, after solving the equations of motion, can be computed from
\begin{equation} \label{chemicalpot}
    \bar{\mu}_{B} =  \frac{u_2}{3} + \int_{u_2}^{\infty} du \ \frac{\nbq}{u^{5/2}\sqrt{f}} \, , 
\end{equation}
where Eq.\ (\ref{eomA}) has been used. And, after partial integration and using the equations of motion, we compute the free energy density from 
\bea \label{freeenergyy}
    \bar{\Omega} & =& - \int_{\ukk}^{\infty} du \ \frac{u^{5/2}}{2 \sqrt{f}} \left[g_2 +   \frac{2(\nbq)^2}{u^5}\right] + \frac{\bar{\mu}_{B}\bar{n}_{B}}{2} + \frac{\bar{J}_{A,3}^3\bar{q}}{2} \, .
\eea
Since we are using the YM approximation and our action vanishes for vanishing gauge fields, the free energy is finite and does not require any renormalization. The free energy density of the vacuum is $\bar{\Omega}=0$.

\subsection{CDW solution (metastable branch)}
\label{CDWmeta}

As our numerical results will show, for decreasing baryon density $u_1,u_2\to u_{\rm KK}$ and $h(u),\eta(u)\to 0$ for all $u\in [u_1,u_2]$, while $h(u)$, $\eta(u)$ remain nonzero for $u\in [u_2,\infty]$. As a consequence, the configuration constructed in the previous subsection is continuously connected to a configuration where the only discontinuities of $h(u)$, 
$\eta(u)$ are at $u=u_{\rm KK}$ and where these functions are nonzero everywhere on the branes. It is useful to treat this configuration separately. To this end, we denote the values at the discontinuity by 
\be
h_c \equiv h(u\to \ukk) \, , \qquad \eta_c \equiv \eta(u\to \ukk) \, , 
\ee
and write the behavior close to $\ukk$ as 
\begin{equation}
  h(u) = h_c + h_{(1)} (u - \ukk)^{1/2} + \dots \, , \qquad \eta(u) = \eta_c + \eta_{(1)} (u - \ukk)^{1/2} + \dots \, .
\end{equation}
Since the only discontinuous point is fixed at the tip of the flavor branes, the only parameters that need to be determined from the stationarity of $\bar{\Omega}$ are $h_c$, $\eta_c$, and $\bar{q}$. Stationarity with respect to $h_c$ and $\eta_c$ 
gives $\pi_h(u_{\rm KK}) = \pi_{h_3}(u_{\rm KK})=0$, which can be written as 
\bea
\hat{A}_0(u_{\rm KK}) = \frac{\ukk^2(h_{(1)} + \eta_{(1)})}{2\sqrt{3} \lambda_0 h_c^2} \, ,
\qquad 
h_{(1)}h_c = (h_{(1)} + \eta_{(1)})(h_c + \eta_c) \, ,
\eea
while stationarity with respect to $\bar{q}$ is again equivalent to the vanishing of the axial current, 
\bea
0=\bar{J}_{A,3}^3 = \frac{\ukk^2 \sqrt{3} (h_{(1)} + \eta_{(1)})}{8} +  \frac{\lambda_0^2}{4} \int_{\ukk}^{\infty} \frac{du \,  h^2}{u^{1/2}\sqrt{f}} \left[2 (h + \eta) + \frac{3 \nbq}{\lambda_0 u^2}\right] \, .
\eea
The baryon density has the simpler form 
\be
\bar{n}_B  = - \frac{3\lambda_0}{4}h_c^2(h_c+\eta_c) \, ,
\ee
and we have 
\begin{equation}
    \nbq = \frac{3 \lambda_0}{4}\left[h^2(h+\eta) - h_c^2(h_c + \eta_{c})\right] \, .
\end{equation}
The axial currents in the transverse directions are 
\begin{equation}
    \bar{J}_{A,1}^1 = \bar{J}_{A,2}^2 = \frac{\ukk^2 \sqrt{3} h_{(1)}}{8}   + 
    \frac{\lambda_0^2}{4}\int_{u_{\rm KK}}^\infty\frac{du\, h}{u^{1/2}\sqrt{f}}\left[h^2+(h+\eta)^2+\frac{3(h+\eta)\bar{n}_BQ}{\lambda_0 u^2}\right] \,, 
\end{equation}
and the baryon chemical potential is 
\begin{equation}
    \bar{\mu}_{B} = \hat{A}_0(u_{\rm KK}) + \int_{\ukk}^\infty du \ \frac{\nbq}{u^{5/2}\sqrt{f}}\, .
\end{equation}
The free energy can be evaluated using Eq.\ (\ref{freeenergyy}).

\section{Numerical results}
\label{sec:prelimi}

The following results are based on the numerical evaluation of the equations derived in the previous subsections. We explain the details of the numerical procedure in Appendix \ref{app:num}, which makes use of the asymptotic expansions explained in Appendix \ref{app:UV}. Here we focus on the results and the physical interpretation. 

\subsection{Gauge field profiles}
\label{sec:profiles}

\begin{figure} [t]
\begin{center}
\hbox{\includegraphics[width=0.33\textwidth]{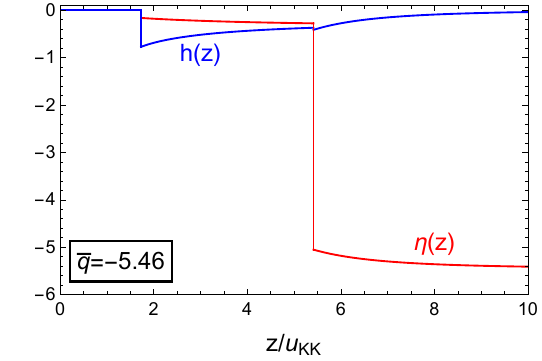}\includegraphics[width=0.33\textwidth]{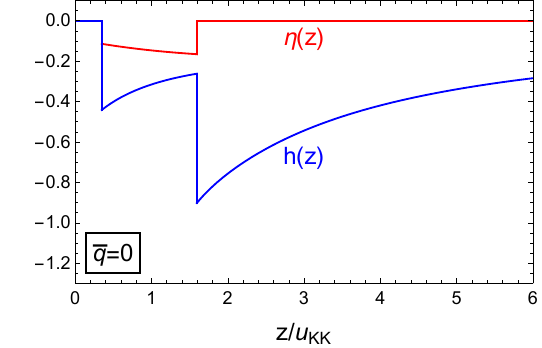}\includegraphics[width=0.33\textwidth]{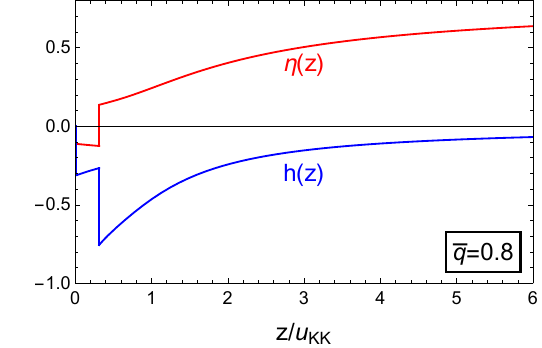}}
\caption{Functions $h(z)$ (blue) and $\eta(z)$ (red) for a dimensionless chemical potential $\bar{\mu}_{B}=1$ and 't Hooft coupling $\lambda=16.6$, at three different values of the dimensionless CDW wavenumber $\bar{q}$. The boundary values are $h(\infty)=0$ and $\eta(\infty)=\bar{q}$. In each case, the magnitudes and locations of the discontinuities are determined dynamically. The lower right panel of Fig.\ \ref{fig:schematic} is a schematic rendition of the left panel, $\bar{q}=-5.46$, which corresponds to the stationary point of the free energy. } 
\label{fig:profiles}
\end{center}
\end{figure}

We start by discussing the bulk profiles of the functions $h(z)$ and $\eta(z)$. They are shown in Fig.\ \ref{fig:profiles} for $\bar{\mu}_B=1$ and three different values of the CDW wavenumber $\bar{q}$. Here we only show solutions of the stable branch discussed in Sec.\ \ref{CDWstable} (shown schematically in the bottom right panel of Fig.\ \ref{fig:schematic}). Preempting the result of the next subsection, the value of $\bar{q}$ in the left panel corresponds to the stationary point. We have set the 't Hooft coupling to $\lambda=16.6$, following the parameter fit using the pion decay constant and the $\rho$ meson mass (setting $N_c=3$) \cite{Sakai_2005}. Since the results of this subsection are of qualitative nature, we present them in terms of dimensionless quantities, which does not require a choice of our second model parameter $M_{\rm KK}$. We shall discuss the dependence of our results on the coupling and introduce physical units in Secs.\ \ref{sec:CDWwin} and \ref{sec:speed}. The main observations from Fig.\ \ref{fig:profiles} are as follows:

\begin{itemize}

\item For zero wavenumber, $\bar{q}=0$ (middle panel), the configuration remains anisotropic in the bulk: $\eta(z)$ is nonzero in the segment between the two discontinuities, i.e., $A^3_3(z)\neq A_1^1(z)=A_2^2(z)$. This shows that our CDW solution is not continuously connected to the $D_{RL}$ configuration (top right panel of Fig.\ \ref{fig:schematic}). 

\item As $|\bar{q}|$ is increased, the UV segment of $\eta(z)$ becomes obviously nontrivial. For $\bar{q}<0$, there is a point where the partial contributions from $h(z)$ and $\eta(z)$ to the axial current $\bar{J}_{A,3}^3$ cancel each other. Hence in the left panel the leading-order $z\to\infty$ behavior of the red and blue curves is identical in magnitude and opposite in sign. This can be interpreted as a cancellation of baryonic and mesonic contributions to the axial current, also  observed in a field-theoretic treatment \cite{Pitsinigkos:2023xee}.

\item Our solution ceases to exist for sufficiently large and positive $\bar{q}$. The reason can be explained with the help of the right panel, where we see that both discontinuities have moved towards the tip of the flavor branes at $z=0$. Indeed, for even larger $\bar{q}$ we find that they  turn into a single discontinuity at $z=0$, thus connecting to the branch of (metastable) solutions discussed in Sec.\ \ref{CDWmeta} (shown schematically in the bottom left panel of Fig.\ \ref{fig:schematic}). 

\item The solutions are not invariant under $\bar{q}\to-\bar{q}$. This is not expected on physical grounds. Since there is no external field and no other 3-vector apart from the wavevector $\vec{q}$, the system should not change under a rotation and thus a sign change of $\vec{q}$. We will discuss the reason for this artifact in more detail in the following subsection. 

\end{itemize}

\subsection{Properties of the nuclear CDW}\label{sec:prop}

\begin{figure} [t]
\begin{center}
\hbox{\includegraphics[width=0.5\textwidth]
{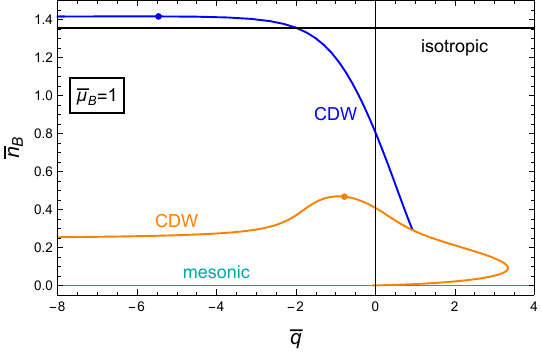}
\includegraphics[width=0.5\textwidth]{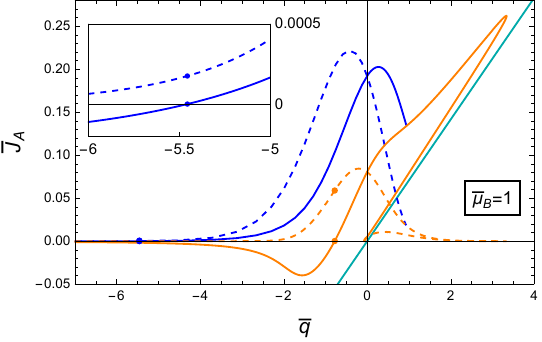}}
\caption{Dimensionless baryon number density  (left) and axial currents (right) as a function of the dimensionless CDW wavenumber, for $\lambda=16.6$ and $\bar{\mu}_B=1$. Both panels show the results of both CDW branches (blue: stable, Sec.\ \ref{CDWstable}, and orange: metastable, Sec.\ \ref{CDWmeta}), and the purely mesonic CDW solution (cyan) that is identical with chiral perturbation theory. The isotropic nuclear matter solution is shown in black (and has zero axial currents). In the right panel, solid lines correspond to $\bar{J}_{A,3}^3$, dashed lines to $\bar{J}_{A,1}^1=\bar{J}_{A,2}^2$. Dots in both panels mark the value of $\bar{q}$ where the free energy density is minimized locally in both CDW branches, corresponding to   $\bar{J}_{A,3}^3=0$. } 
\label{fig:nBJ}
\end{center}
\end{figure}

\begin{figure} [t]
\begin{center}
\includegraphics[width=0.5\textwidth]{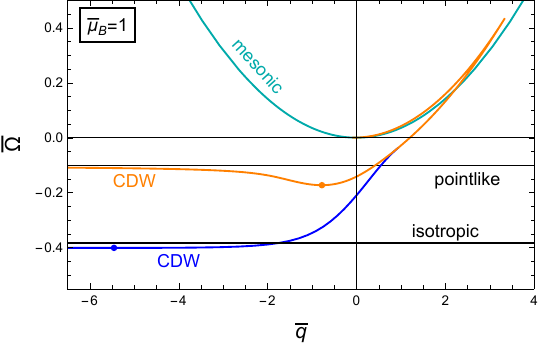}
\caption{Dimensionless free energy densities, with the same parameters and conventions as in Fig.\ \ref{fig:nBJ}. We have added the free energy density of isotropic (1-layer) pointlike baryonic matter, to which the metastable CDW branch seems to asymptote.}
\label{fig:OmQ}
\end{center}
\end{figure}

Based on the solutions to the equations of motion, such as those shown in Fig.\ \ref{fig:profiles}, we can now study the physical properties of the nuclear CDW. To this end, we keep, for now, the coupling fixed at $\lambda=16.6$ and the chemical potential fixed at $\bar{\mu}_B=1$. We compute baryon number density and axial currents, shown in Fig.\ \ref{fig:nBJ}, and the free energy density, shown in Fig.\ \ref{fig:OmQ}, as a function of the CDW wavenumber. In both figures, we include, for comparison, the results for the mesonic CDW (cyan curves) and for isotropic nuclear matter (black curves). Here, mesonic CDW refers to the solution discussed in Sec.\ \ref{sec:CDWmes}, which is identical to the result from leading-order chiral perturbation theory. This phase has, naturally, zero baryon number. Its axial current and free energy are given by the analytic results (\ref{Jmeson}) and (\ref{OmMes}). Its free energy has a minimum at $\bar{q}=0$, i.e., without baryons the system is isotropic. The result for isotropic nuclear matter is obtained from the $D_{RL}$ configuration, the energetically preferred phase among the isotropic baryonic solutions \cite{Ecker:2025sjb}, which is obviously independent of $\bar{q}$. 

The asymmetry with respect to the sign of $\bar{q}$ in the CDW solutions is manifest in all three panels. It is best understood from the currents in the right panel of Fig.\ \ref{fig:nBJ}. First of all we see that all components of the currents are the same at this point: dashed and solid lines intersect at $\bar{q}=0$. More importantly, even for $\bar{q}=0$ the axial currents are nonzero in both CDW configurations. This means that the artifact of the isotropic $D^0$ configuration, cured by the $D_{RL}$ configuration, is brought back in the presence of a CDW. The artificial current at $\bar{q}=0$ represents a bias towards a certain direction in position space. This explains why the system behaves differently -- in the presence of this bias -- for different directions of $\vec{q}$ (here different signs of $\bar{q}$). Within our ansatz we have not found a solution to eliminate this artifact. The reason is that our ansatz necessarily locks baryon number with spatial rotations. Therefore, the system is only invariant under {\it simultaneous} sign changes of $\bar{q}$ and $\bar{n}_B$ (and hence $\bar{\mu}_B$), not under changing the sign of $\bar{q}$ alone.

As we can see in the right panel of Fig.\ \ref{fig:nBJ}, this issue is alleviated at the minimum of the free energy (blue dot): While the axial current in the direction of the CDW is zero by construction at this point, also the transverse components of the current ``almost'' vanish. As the inset shows, the transverse current is smaller by a factor of about $10^{-3}$ at the minimum compared to its value at $\bar{q}=0$.

The free energy of all phases is shown in Fig.\ \ref{fig:OmQ}. The local minima of both CDW branches are marked by  dots. We see that, by adding nuclear matter, the minimum has moved away from $\bar{q}=0$, where it sits for the mesonic case. For the metastable (orange) branch the minimum is clearly visible even without marker. The free energy of the stable (blue) branch is very flat around the minimum (zooming in to this region shows the minimum clearly, i.e., the numerical uncertainty of the marked point is negligible on the given scale of the plot). Most importantly, we observe that the CDW solution has lower free energy than isotropic nuclear matter. For $\bar{q}\to -\infty$ both CDW phases appear to asymptote to nontrivial configurations. Interestingly, we find that the free energy of the metastable (orange) branch seems to asymptote to that of pointlike baryons, which we have added for comparison in the figure. The stable branch does not seem to asymptote to the isotropic $D_{RL}$ phase but to a nontrivial combination of a $D_{RL}$ block and a pointlike contribution at $u_2$. The details of such a new configuration are not relevant for our main result but would be interesting to explore in future work.

\subsection{CDW favored over isotropic nuclear matter} \label{sec:CDWwin}

We now extend the results to arbitrary values of the baryon chemical potential. To this end, we focus on the local minimum, where the net axial current along the direction of the CDW vanishes. Also, we focus on the  stable CDW branch (blue curves in Figs.\ \ref{fig:nBJ} and \ref{fig:OmQ}); we have checked that the ``metastable branch'' indeed has larger free energy for all $\bar{\mu}_B$. We employ  three different values of the 't Hooft coupling $\lambda$ to study the dependence of our results on the coupling strength. Besides the value used in the previous subsection, $\lambda=16.6$, we also show results for $\lambda=7.1$, closer to matching saturation properties of nuclear matter in the $D^0$ configuration \cite{Kovensky:2021kzl}, and $\lambda=2.5$. We recall that our gravity approximation is only strictly valid in the infinite-coupling limit, and thus results for small values of the coupling should not be taken too literally. 

\begin{figure} [t]
\begin{center}
\hbox{
\includegraphics[width=0.5\textwidth]{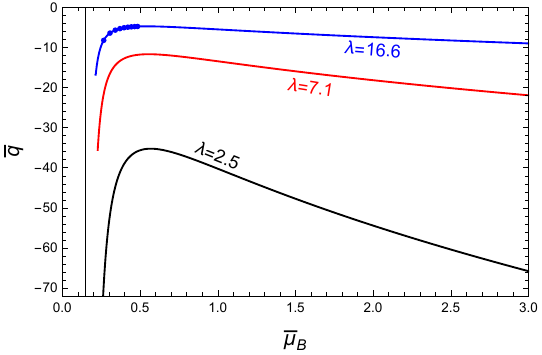}
\includegraphics[width=0.5\textwidth]{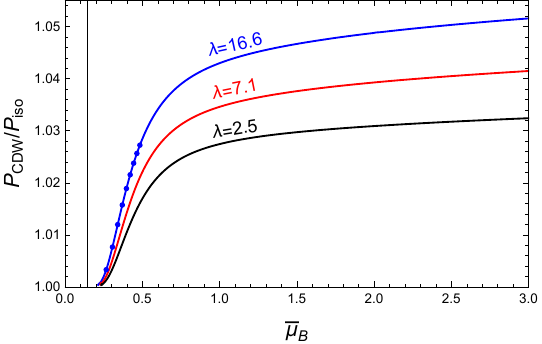}}
\caption{Dimensionless CDW wavenumber at the free energy minimum (left) and ratio of CDW to isotropic pressures (right) as a function of the dimensionless baryon chemical potential for three different values of the 't Hooft coupling $\lambda$. The thin  vertical lines mark $\bar{\mu}_B=u_{\rm KK}/3$, below which only the vacuum solution exists (the curves do not reach down to that value due to numerical difficulties). For $\lambda=16.6$, the dots mark baryon densities $n_{B} = (2,3,4,\dots,10)n_0$ (from left to right), where $n_0 = 0.15 \ \mathrm{fm}^{-3}$, computed with $\Mkk = 949\, {\rm MeV}$. } 
\label{fig:pressure}
\end{center}
\end{figure}

The results are shown in Fig.\ \ref{fig:pressure}. Both panels suggest that the CDW solution extends down to $\bar{\mu}_B=u_{\rm KK}/3\simeq0.148$, where its free energy approaches that of the vacuum and the baryon density goes to zero. (Due to numerical difficulties close to that value, our curves do not exactly reach down to that point.) This is exactly the value of the baryon mass in the pointlike approximation \cite{Bergman:2007wp}. And indeed, our solutions become more and more pointlike as we approach that value: The domain $[z_1,z_2]$ where $h(z)$ is nonzero becomes smaller and moves towards $z=0$. This is the same qualitative behavior as for the $D_{RL}$ configuration of isotropic baryonic matter \cite{Ecker:2025sjb}. Pointlike baryons, $D_{RL}$, and our CDW exhibit the same (unphysical) second-order baryon onset. This is  in  contrast to the $D^0$ configuration, which shows a first-order baryon onset.

 In the dimensionless units chosen here, the curves in Fig.\ \ref{fig:pressure} do not require any choice of $M_{\rm KK}$. For $\lambda=16.6$ we have put the result in a physical context by indicating the baryon number density in multiples of nuclear saturation density $n_0$. This does require a value  for $M_{\rm KK}$, which we have chosen according to the fit to the pion decay constant and the rho meson mass, $M_{\rm KK}=949\, {\rm MeV}$ \cite{Sakai_2005}. Here, $n_0=0.15\, {\rm fm}^{-3}$ is merely a useful physical scale; due to the unphysical second-order onset, there is no saturation density for our holographic nuclear matter. We see that for this parameter choice only the regime $\bar{\mu}_B\lesssim 0.5$ matters for the physics of neutron stars, where the density is not expected to become larger than a few times saturation density. The parameter fit only serves as a rough orientation and should be taken with care; it is known that reproducing vacuum properties such as rho meson mass and pion decay constant are often in tension with medium properties, even in more sophisticated versions of the model \cite{Kovensky:2026zdd}.

The left panel of Fig.\ \ref{fig:pressure} shows the wavenumber of the CDW. Interestingly, there is a lower bound, $|\bar{q}|\gtrsim 4.7$ for $\lambda=16.6$. With $M_{\rm KK}=949\, {\rm MeV}$ this translates to  $q\gtrsim 2.9\, {\rm GeV}$. In the regime relevant for neutron stars $|\bar{q}|$ decreases with density, while it increases for chemical potentials beyond that regime. This behavior is different from field-theoretic results, where $q$ increases monotonically with $\mu_B$ and is of the order of a few hundred MeV in the relevant density regime, see for instance Fig.\ 2 in Ref.\ \cite{Pitsinigkos:2023xee}. 

One of the main results of this paper is shown in the right panel, where we show the pressure $P=-\Omega$ of the nuclear CDW, compared to the pressure of isotropic nuclear matter in the $D_{RL}$ configuration. For all $\lambda$ and $\bar{\mu}_B$ shown here the anisotropic configuration has a larger pressure and thus is the favored phase. Moreover, the difference in pressures becomes larger for larger couplings.

\subsection{Discussion} \label{sec:disc}

The most striking result is that the nuclear CDW is energetically favored over isotropic nuclear matter for all densities. Let us first put this result into the context of Ref.\ \cite{Chuang:2010ku}. In this reference, it was found that holographic nuclear matter in the WSS model becomes unstable towards the formation of anisotropic phases for large baryon densities. In fact, this study shows an onset of the instability at about 20 times the onset chemical potential, $\bar{\mu}_B\sim 3$ in our units, a chemical potential far beyond realistic values inside neutron stars. This result is based on the pointlike approximation of baryons and, in contrast to our study, only the instability of the isotropic phase was investigated, not the anisotropic phase itself that resolves the instability. Our study extends these results in two ways. Firstly, we show that even the $D_{RL}$ configuration of isotropic nuclear matter, which lowers the free energy compared to the pointlike case \cite{Ecker:2025sjb}, is energetically disfavored compared to an anisotropic phase. And secondly, we do construct such an anisotropic phase -- in the form of the CDW -- and thus show that isotropic nuclear matter is not only unstable at ultra-high chemical potentials, but also metastable at low densities, including densities relevant for neutron stars. This does not contradict Ref.\ \cite{Chuang:2010ku}: It is conceivable that nuclear matter, be it in the pointlike or $D_{RL}$ configuration, is locally, but not globally, stable at low and intermediate densities, while it is locally unstable at ultra-high densities. 

Our results appear to be in tension with recent results on the nuclear CDW in a field-theoretic model \cite{Pitsinigkos:2023xee, Papadopoulos:2024agt}. That model was based on nucleonic degrees of freedom which   interact via meson exchange, and it was evaluated by treating mesons on the mean-field level. It was found that, depending on the model parameters, the CDW solution either does not exist or is  the favored phase only in a limited intermediate density regime. And, if astrophysical constraints from neutron star data are taken into account, the model parameters must be such that there is simply no CDW solution for any density \cite{Papadopoulos:2024agt}. Of course, neither of these approaches, the nucleon-meson model and our holographic approach, describes QCD in a controlled way and thus one might simply argue that each of these apparently contradicting results can be due to model artifacts. Nevertheless, there might be some lessons to be learned from this comparison. To begin with, the existence of the CDW appears to be very sensitive to the details of the model and to the coupling strength. Moreover, it is worth pointing out that even within the nucleon-meson model different approximations can lead to vastly different results. References \cite{Pitsinigkos:2023xee, Papadopoulos:2024agt} (and many other phenomenological studies on the CDW) make use of weak-coupling techniques even though the numerical values of the nucleon-meson coupling constants are large after fitting them to reproduce low-density nuclear matter properties. If nucleonic vacuum fluctuations are ignored \cite{Heinz_2015}, the CDW is favored in a much larger parameter region than in the presence of these fluctuations, see Ref.\ \cite{Pitsinigkos:2023xee} for a comparison of both approximations. Our results, which do  capture strong-coupling physics correctly, may therefore signal that the effect of the nucleonic vacuum fluctuations, which suppress the CDW, is overestimated in the approximation of Ref.\ \cite{Papadopoulos:2024agt}. 

We should also keep in mind that our results are only strictly valid in the large-$N_c$ regime and that this regime might be favorable for our anisotropic phase. In QCD at asymptotically large densities, where the coupling is small, condensation of particle-hole pairs of quarks is possible, necessarily with nonzero momentum  \cite{Deryagin:1992rw}, see also Ref.\ \cite{Rapp:2000zd} for a model study away from the asymptotic limit. It was shown that this pairing is favored over zero-momentum Cooper pairing (and over unpaired quark matter) at a large number of colors, $N_c\gtrsim 1000\, N_f$ \cite{Shuster:1999tn}. This is a weak-coupling result in deconfined quark matter and the resulting phase is similar, but not identical to our CDW (although it is often referred to as a CDW in the literature as well). Nevertheless, it may suggest that large $N_c$ generally favors the formation of a CDW, or a CDW-like phase, which renders our result less surprising. 

Let us also comment on the fact that our holographic nuclear matter is anisotropic directly after the baryon onset (assuming that the curves in the right panel of Fig.\ \ref{fig:pressure} remain above 1 also in the small gap that is left due to numerical issues). We know that nuclear matter at the physical onset, i.e., at saturation density, is homogeneous and isotropic, for instance from large nuclei \cite{Reinhard:2005nj,Horowitz:2020evx}. Therefore, this is an unphysical result. We need to keep in mind, however, that within our homogeneous ansatz already the isotropic $D_{RL}$ configuration is unphysical in the sense that it predicts a second-order baryon onset. Therefore, the small-density region cannot be taken too literally to begin with. This is consistent with our approximation: Working with the spatially homogeneous ansatz can only be a good approximation for sufficiently large densities, where the instantons in the bulk start to overlap. Our result should mainly be understood as a demonstration that (and how) the CDW can be constructed in holographic nuclear matter; and that, within the given approximation, it has larger pressure at any given chemical potential than the isotropic phase, including the high-density regime, where we do trust our approximation of homogeneous gauge fields.

\subsection{Speed of sound}
\label{sec:speed}

\begin{figure} [t]
\begin{center}
\includegraphics[width=0.5\textwidth]{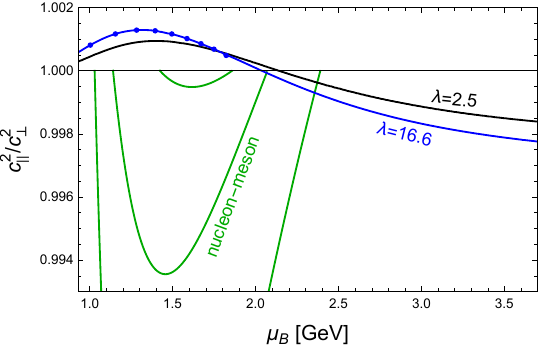}
\caption{Ratio of the two sound speeds (squared) longitudinal and transverse to the CDW wavevector $\vec{q}$ as a function of the baryon chemical potential. Black and blue curves correspond to our holographic calculation (for two of the three values of the 't Hooft coupling of Fig.\ \ref{fig:pressure}). Green curves correspond to the field-theoretic calculation within the nucleon-meson model of Refs.\ \cite{Pitsinigkos:2023xee, Papadopoulos:2024agt}, for three values of the nucleon mass at saturation $M_0 = (0.82, 0.83, 0.84)m_N$ (top to bottom), where  $m_N=939\, {\rm MeV}$ is the vacuum mass of the nucleon. As in Fig.\ \ref{fig:pressure}, the dots on the blue curve 
mark $n_{B} = (2,3,4,\dots,10)n_0$.} 
\label{fig:speedofsound}
\end{center}
\end{figure}

To further understand the properties of our CDW solution, and having in mind observable effects of a strongly-coupled CDW in neutron stars, we would like to know how ``large'' the anisotropy in our system is. As a measure for the anisotropy we will compute the sound speeds in the directions longitudinal and perpendicular to the wavevector $\vec{q}$ and discuss the deviation of their ratio from 1. We derive the sound speed from the general hydrodynamic equations and insert the thermodynamic results of the holographic calculation. The identification of the sound mode is nontrivial because the CDW has an additional massless mode. The reason is that the CDW is not invariant under independent spatial translations along $\vec{q}$ and chiral rotations in the $\sigma$-$\pi_3$ sector. Only joint transformations leave the CDW state invariant. Consequently, there is one Goldstone mode, which involves fluctuations in $\vec{q}$. We present the hydrodynamic derivation in Appendix \ref{app:sound}, including density fluctuations and fluctuations in $\vec{q}$. Here, in the main part, we focus on the pure density fluctuations, where transverse and longitudinal sound speeds relative to $\vec{q}$ are  
\bea\label{cc}
c_\perp^2 = \frac{n_B}{\mu_B} \left(\frac{\partial n_B}{\partial \mu_B}\right)^{-1} \, , \qquad   c_{||}^2 = c_\perp^2\left(1-\frac{q}{n_B}\frac{\partial n_B}{\partial q}\right) \, .
\eea
The corresponding velocity fluctuations fulfill the relation 
\bea \label{dvv}
\frac{\delta v_{||}}{\delta v_\perp}\tan\theta = \frac{c_{||}^2}{c_\perp^2} \, ,
\eea
where $\theta$ is the angle between $\vec{q}$ and the direction of propagation of the sound wave.
The derivatives in Eq.\ (\ref{cc}) are computed numerically from our holographic solution. The ratio of longitudinal and perpendicular speeds of sound is shown in Fig.\  \ref{fig:speedofsound} for two different values of the 't Hooft coupling as a function of the baryon chemical potential. The baryon chemical potential is given in physical units, which requires a choice of $M_{\rm KK}$. For $\lambda=16.6$ we have chosen $M_{\rm KK}=949\, {\rm MeV}$, as in Fig.\ \ref{fig:pressure}, while for the smaller value of $\lambda$ we have chosen $M_{\rm KK}$ such that the product $\lambda M_{\rm KK}$ is kept fixed.  This is a somewhat arbitrary choice to facilitate the comparison. Physically it can be understood as keeping the (unrealistically small) vacuum mass of the baryon the same for both coupling strengths, $m_N \simeq 560\, {\rm MeV}$, as read off from the second-order baryon onset. We compare the holographic result with the one computed in the field-theoretic approach of Refs.\ \cite{Pitsinigkos:2023xee, Papadopoulos:2024agt}. For a meaningful comparison, the field-theoretic results are computed in the chiral limit, i.e., with vanishing pion mass, and for isospin-symmetric nuclear matter, to match our holographic setup. More specifically, the parameter fit of the right panel of Fig.\ 4 of Ref.\ \cite{Papadopoulos:2024agt} is employed, and we show the results for three different values of the nucleon mass at saturation $M_0$. Varying this mass can be understood as scanning the parameter space of the model (keeping known low-energy properties of nuclear matter fixed by adjusting other model parameters). All three values of $M_0$ used here allow for a CDW solution in an intermediate range of $\mu_B$. In Fig.\ \ref{fig:speedofsound}
this range is bounded by the endpoints of the green curves, where they attach to the isotropic result $c_{||}=c_\perp$. At the lower boundary, this is a direct consequence of $q=0$. At the upper boundary, $q$ is nonzero but the effective nucleon mass vanishes.  Since this mass is proportional to the amplitude of the CDW, the thermodynamics becomes independent of $q$ and the $q$-derivative in the longitudinal speed of sound (\ref{cc}) vanishes, hence $c_{||}=c_\perp$ also at the upper boundary.

\begin{figure} [t]
\begin{center}
\includegraphics[width=0.4\textwidth]{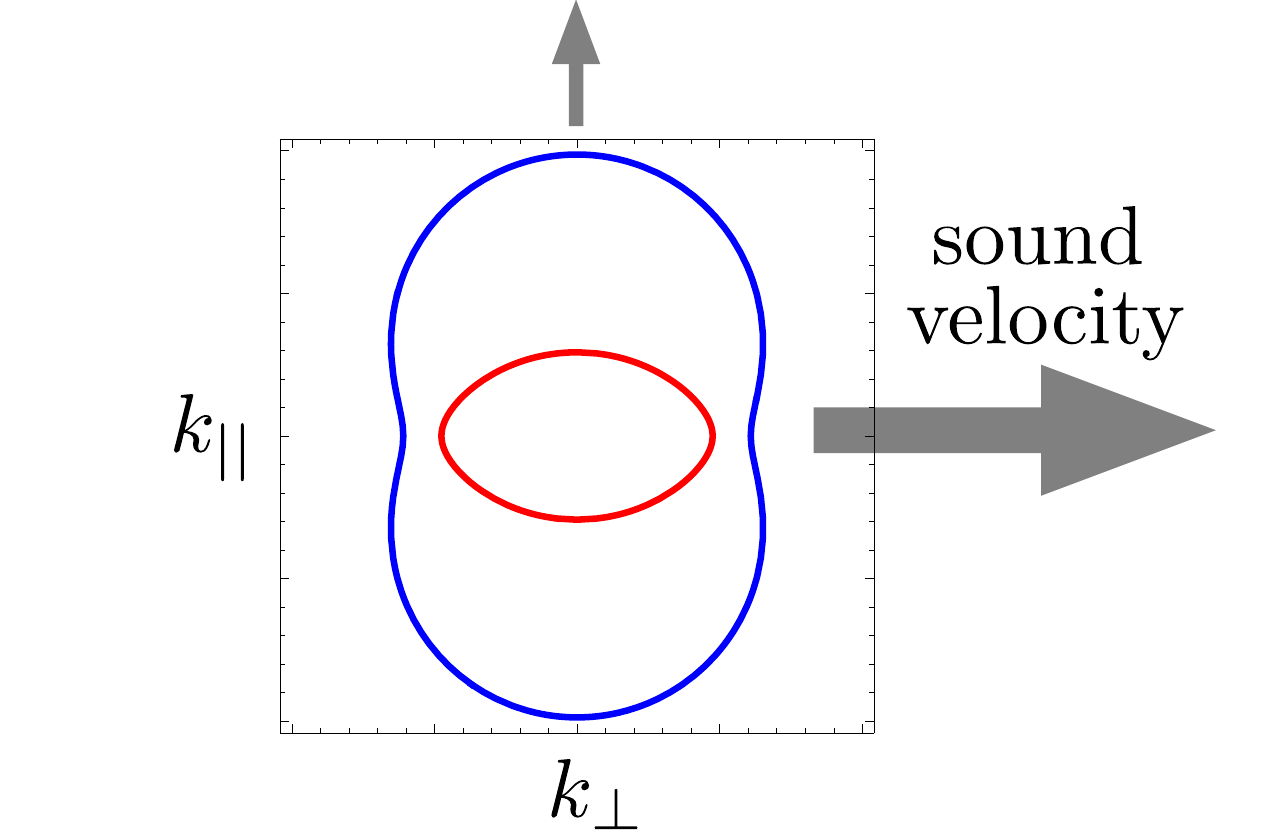}
\caption{Illustration of the anisotropic speed of sound in the nuclear CDW from a non-holographic calculation based on quasiparticles. The blue and red curves are the Fermi surfaces of the two nucleonic spin states, non-degenerate due to the CDW. Momentum components are longitudinal, $k_{||}$,  and transverse, $k_\perp$, to the wavevector $\vec{q}$. In the field-theoretic nucleon-meson model \cite{Pitsinigkos:2023xee, Papadopoulos:2024agt} and within our non-interacting toy model the speed of sound is larger in the transverse directions, as indicated by the arrows. This is in contrast to the holographic strong-coupling result.} 
\label{fig:fermi}
\end{center}
\end{figure}

There are two main observations from the holographic result: Firstly, the deviation from the isotropic limit is smaller than 0.2\% for all chemical potentials up to about $3\, {\rm GeV}$. Secondly, the longitudinal sound speed is larger than the perpendicular one for small chemical potentials (all chemical potentials relevant for the physics of neutron stars). In view of the field-theoretic results, where this is never the case, let us 
focus on this observation. Should we expect matter to be stiffer along or perpendicular to the CDW? In the nucleon-meson model, the nucleonic dispersion relations in the presence of a CDW are \cite{Pitsinigkos:2023xee}
\begin{equation}
\label{CDWdisp}
   E_k^\pm = \sqrt{\left(\sqrt{k_{||}^2 + M^2}\pm q\right)^2 + k_{\perp}^2} \, , 
\end{equation}
where $M$ is the (effective) nucleon mass, and the single-particle momentum $\vec{k}$ is split into components perpendicular and longitudinal to $\vec{q}$. The presence of the CDW lifts the degeneracy of the spin states, hence there are two different Fermi surfaces, see Fig.\ \ref{fig:fermi}. For $q=0$, these are spherical, identical Fermi surfaces. As $q$ is increased they become distinct and elongated; for the majority species [larger Fermi surface, minus sign in Eq.\ (\ref{CDWdisp})] this elongation is in the direction of $\vec{q}$ (prolate), for the  minority species (smaller Fermi surface, plus sign) perpendicular to $\vec{q}$ (oblate),
as  shown in Fig.\ \ref{fig:fermi}.  
 
With this picture in mind, let us construct a simple toy system. First we recall that for free fermions with dispersion $E_k=\sqrt{k^2+m^2}$, chemical potential $\mu$, and number density $n$, the speed of sound can be written as 
\begin{equation}
\label{speedvel}
    c_s^2 \equiv \frac{n}{\mu}\left(\frac{\partial n}{\partial \mu}\right)^{-1} = \frac{v_F^2}{3} \, ,
\end{equation}
with the Fermi velocity
\begin{equation}
    v_{F} \equiv 
    \frac{\partial E_k}{\partial k} \bigg|_{k = k_F} \, ,
\end{equation}
where $k_F$ is the Fermi momentum. This is easy to understand: Sound waves are density oscillations; compressing the system populates states just above the Fermi sphere, whose velocity is given by the Fermi velocity. Hence, the resistance to compression, and thus the stiffness, increases with the Fermi velocity. Now we write down a simple dispersion relation that captures the (approximately) elliptic form of the Fermi surface created by the CDW,
\begin{equation}
    E_k = \sqrt{\alpha_\perp^2 k_\perp^2 + \alpha_{||}^2 k_{||}^2 + m^2} \, ,
\end{equation}
with parameters $\alpha_\perp$, $\alpha_{||}$. The longitudinal and transverse Fermi momenta are given by $\mu=E_k$ for $\vec{k}=\vec{k}_{F,||}$ and $\vec{k}=\vec{k}_{F,\perp}$, respectively, and the Fermi velocities become (after eliminating $\alpha_\perp$, $\alpha_{||}$ in favor of $\mu$ and $m$)
\be
v_{F,||} = \frac{\mu^2-m^2}{k_{F,||}\mu } \, ,\qquad v_{F,\perp} = \frac{\mu^2-m^2}{k_{F,\perp}\mu } \, .
\ee
Consequently, 
\bea \label{vkratio}
\frac{v_{F,||}}{v_{F,\perp}} = \frac{k_{F,\perp}}{k_{F,||}} \, .
\eea
This relation shows that the Fermi velocity is smaller in the direction of the elongation of the Fermi ellipsoid. In the case of the CDW, the majority species 
thus has a smaller Fermi velocity in the longitudinal direction with respect to $\vec{q}$. A density oscillation in a sound wave affects those particles most that have the largest velocity component in the direction of propagation of the wave. This is supported by the result for the fluctuations (\ref{dvv}): A nearly longitudinal sound wave, i.e.,  small $\theta$, requires $\delta v_{||}\gg \delta v_\perp$, and analogously $\delta v_{\perp}\gg \delta v_{||}$ for a nearly perpendicular sound wave. Therefore, in a simple picture based on the result (\ref{speedvel}), we assume the longitudinal (transverse) sound speeds to be predominantly given by longitudinal (transverse) Fermi velocities. Hence, Eq.\ (\ref{vkratio}) suggests that, only considering the majority species, $c_{||}<c_\perp$.  

Potentially, the minority species may counteract this conclusion, but its contribution is suppressed by the ratio of the density contributions: To illustrate this, let us for simplicity go back to an isotropic system with two species with densities $n_1$ and $n_2$, both carrying the same charge (here baryon number) with corresponding chemical potential $\mu$, such that $n=n_1+n_2$. Then, with Eq.\ (\ref{speedvel}) we can write the speed of sound as 
\begin{equation}
    c_s^2 =  \frac{1}{3}\frac{n_1 + n_2}{\frac{n_1}{v_{F,1}^2} + \frac{n_2}{v_{F,2}^2}} = \frac{v_{F,1}^2}{3}\left[1+\left(1-\frac{v_{F,1}^2}{v_{F,2}^2}\right)\frac{n_2}{n_1} +{\cal O}\left(\frac{n_2^2}{n_1^2}\right)\right] \, ,
\end{equation}
where $v_{F,1}$ and $v_{F,2}$ are the Fermi velocities of the two fermion species. We see that while for a single-species system the speed of sound is solely given by the Fermi velocity, the two-species result involves the two densities. We have expanded the result for $n_2\ll n_1$ to make explicit that the Fermi velocity of the minority species enters at subleading order to the speed of sound. 

We conclude that the speed of sound ratio observed in the nucleon-meson model agrees qualitatively with our simple toy model, as illustrated in Fig.\ \ref{fig:fermi}. The fermions in the toy model are non-interacting, and one therefore expects a sufficiently weakly coupled system to show the same behavior, being stiffer in the transverse direction. The nucleon-meson model, although extrapolated to large values of the nucleon-meson coupling constants, relies on weak-coupling methods. Our holographic model, however, captures strong-coupling effects correctly. And it shows a qualitatively different result -- the system being stiffer in the {\it longitudinal} direction (for a certain range in $\mu$). It is therefore tempting to speculate whether strong coupling is necessary for this reversal in stiffness. Perhaps this observation is even relevant in a more general sense, for systems where the anisotropy is created by a mechanism different from the CDW. The tendency seen from the two different values of $\lambda$ in Fig.\ \ref{fig:speedofsound} seems to support this interpretation
because the maximum value of the ratio $c_{||}/c_\perp$ decreases for smaller coupling.

\section{Summary and outlook}
\label{sec:outro}

We have constructed a nuclear CDW in holography. We have employed the WSS model in the confined geometry and with antipodally separated flavor branes. Nuclear matter is incorporated within the spatially homogeneous ansatz. Making use of the connection of the WSS model to chiral perturbation theory, the wavevector of the CDW is included as a boundary value for a certain non-abelian gauge field component. The resulting gauge field configuration in the bulk contains 4 discontinuities to generate topological baryon number and exhibits partial contributions to the axial current from baryons and mesons which cancel each other at the stationary point of the free energy. We have found that the CDW phase is energetically preferred over isotropic baryonic matter for all values of the baryon chemical potential and in the absence of any external fields. 

We have also pointed out that our solution exhibits unphysical axial currents transverse to the CDW. Even the most widely used approximation   of isotropic nuclear matter in the WSS model is plagued by this artifact -- previously ignored in the literature. The artifact is absent in the more recent approximation for isotropic nuclear matter that resembles our CDW solution and it is milder (small currents) in the CDW solution itself.  

To investigate observable consequences of the anisotropy we have computed the speed of sound longitudinal and transverse to the CDW. The ratio of these sound speeds is close to one (within 0.2\%). Interestingly, for densities relevant for the interiors of neutron stars we found that the CDW is stiffer in the longitudinal direction, in contrast to expectations from weak coupling and from results in a field-theoretic nucleon-meson model. It would be interesting to pursue this observation in future work, to see whether it can be used as a signal for strong coupling. 

Other potential extensions of our work are as follows. To probe the robustness of the CDW it is important to include temperature effects. In weak-coupling approaches it has been argued that the CDW is unstable for arbitrarily small temperatures \cite{Lee:2015bva}. In the WSS model, temperature can be included straightforwardly by working in the deconfined geometry. 
That geometry also allows for the construction of quarkyonic matter by adding string sources in the bulk \cite{Kovensky:2020xif,Kovensky:2026zdd}. It would be interesting to combine quarkyonic matter with a CDW, following suggestions from (large-$N_c$) QCD \cite{Kojo:2009ha,Kojo:2011cn}. Our present results have been obtained in the chiral limit; including a nonzero pion mass \cite{Kovensky:2019bih} is more realistic and, judging from field-theoretic results, might render the CDW less favored \cite{Pitsinigkos:2023xee,Papadopoulos:2024agt}. The holographic calculation can also be improved by going beyond our Yang-Mills approximation, including higher-order terms in the field strengths.
It is also possible to add a magnetic field, which was done in the WSS model with one flavor, pointlike baryonic matter and a resulting anisotropy not unlike our CDW \cite{Preis:2011sp}. One may ask whether the external field further stabilizes the CDW, as expected from field-theoretic studies  \cite{Ferrer:2019zfp,Ferrer:2023xvl}, or if it has the opposite effect as observed in the WSS model in the presence of an axial chemical potential \cite{Fukushima:2013zga}.
We also emphasize that the CDW is only one -- particularly simple -- realization of an anisotropic phase. It is conceivable that more complicated structures are realized in cold and dense QCD and in comparable holographic systems. Therefore, one should generalize our solution to more complicated variants of the CDW \cite{Buballa:2012vm,Takeda:2018ldi} or to spatial modulations in more than one dimension.

Our main point has been to demonstrate that the nuclear CDW can be constructed within holography. It remains to be seen if our configuration is a candidate phase for realistic neutron stars. To this end, a neutron star would have to be constructed, for instance along the lines of Ref.\ \cite{Kovensky:2021kzl} or by combining our strongly-coupled nuclear CDW with realistic low-density nuclear matter from non-holographic approaches. A first step in this direction would be to generalize our results to isospin-asymmetric nuclear matter.

\section*{Acknowledgments}
We thank Christian Ecker, Pavel Kovtun, and Dirk Rischke for valuable comments and discussions. The work of N.K.~is supported by CONICET-Argentina. We acknowledge the  use of artificial intelligence (Claude Opus 5.5) to check our equations and numerical results and for some  minor corrections to the text.

\appendix

\section{Numerical procedure}
\label{app:num}

In this appendix we explain our numerical procedure for the most relevant configuration, the one discussed in Sec.\ \ref{CDWstable} and shown in the bottom right panel of Fig.\ \ref{fig:schematic}. (The configuration of Sec.\ \ref{CDWmeta} is treated with a simpler version of this procedure and does not have to be discussed separately.)  The main idea is to avoid solving all coupled equations simultaneously but rather do so successively, starting with the first nontrivial domain $z\in[z_1,z_2]$, and then moving to the second domain $z\in[z_2,\infty]$. We do the calculation in the $z$ coordinate, where the numerics are somewhat better behaved. We start by choosing a location $z_1$ of the first discontinuity. Then, the conditions (\ref{condition12}) are used to formulate the equations of motion (\ref{eomeom}) for $h(z)$ and $\eta(z)$  as a shooting problem (with an unknown upper boundary $z_2$). We solve these equations together with the condition (\ref{oldA}) for $z_2$, $h_{1+}$, $\eta_{1+}$. This yields functions $h(z)$, $\eta(z)$ for $z\in [z_1,z_2]$,  from which we can then compute the variables $h_{2-}$, $\eta_{2-}$. Next, we consider the domain $z\in[z_2,\infty]$, for which we now know the lower boundary $z_2$. We again have to solve the equations of motion (\ref{eomeom}). They are solved  with the boundary conditions for $h(z)$ and $\eta(z)$ at $z=\infty$ (\ref{boundd}) and the stationarity condition for $\bar{q}$ (\ref{extreme1}) for the variables  $h_{2+}$, $\eta_{2+}$, and $\bar{q}$. In this part of the calculation, it is advantageous to rewrite Eq.\ (\ref{extreme1}) as a differential equation for the auxiliary function $k(u)$:
\bea \label{k}
    k'(u) \equiv \frac{\lambda_0^2 h^2}{4u^{1/2}\sqrt{f}} \left[2  (h + \eta) + \frac{3 \nbq}{\lambda_0u^2}\right] \, , 
    \eea
    with the boundary conditions
    \bea
   k(u_2) =  \frac{u_2^{5/2}\sqrt{f(u_2)}(h_{2+}' + \eta_{2+}')}{4} \, , \qquad k(\infty)=0 \, .
   \eea
We have now determined all free parameters and can evaluate the thermodynamic properties. We always work in the grand-canonical ensemble where we are interested in the free energy density $\bar{\Omega}$ as a function of $\bar{\mu}_B$ and $\bar{q}$. For the given $z_1$ chosen at the beginning, we compute $\bar{\mu}_B$ and $\bar{\Omega}$ from Eqs.\ (\ref{chemicalpot}) and (\ref{freeenergyy}), and, if needed,  the baryon density $\bar{n}_B$ and the axial current $\bar{J}_{A,1}^1=\bar{J}_{A,2}^2$ from Eqs.\ (\ref{nBCDW}) and (\ref{unphys}). By doing this procedure for many values of $z_1$ we obtain the entire branch of solutions. When choosing $z_1$, we have no a priori knowledge about which value the chemical potential will assume. Fixing $\bar{\mu}_B$ beforehand necessarily couples all equations together and we have found this system of equations numerically very challenging. It turns out that for our purposes we can always avoid this calculation and it is sufficient to apply the procedure just described. For instance, the results in Sec.\ \ref{sec:profiles} are presented at fixed $\bar{\mu}_B$ as a function of $\bar{q}$ (away from the $\bar{J}_{A,3}^3=0$ stationary point). In this case, we have solved our equations on a sufficiently fine grid in $z_1$ and $\bar{q}$ and afterwards extracted via interpolation the points belonging to a given $\bar{\mu}_B$.
In general, for good accuracy this requires many grid points, but for each grid point the calculation is a simpler version of the procedure just described because Eq.\ (\ref{k}) is then simply replaced by fixing the value of $\bar{q}$ externally. 

The decay of the functions $h(z)$ and $\eta(z)$ in the UV depends strongly on the baryon density and for small densities their shape is extremely flat (a power law in $z$ but with exponentially small coefficients). Therefore, the finite cutoff in the numerical calculation, say $z_\infty$, must not be too large to avoid numerical issues and is best chosen dynamically as different densities are explored. Also, we employ UV expansions for $h(z)$ and $\eta(z)$, which are given in  Appendix \ref{app:UV}, and  require our functions to satisfy Eqs.\ (\ref{UVV}) and (\ref{kexp}) at $z=z_\infty$ [Eqs.\ (\ref{zh}) for the solution away from the $\bar{J}_{A,3}^3=0$ stationary point].

\section{UV expansion of non-abelian gauge field components}
\label{app:UV}
The asymptotic behavior of the functions $h(z)$ and $\eta(z)$ for large $z$ up to order $z^{-N/3}$ can be written as 
\begin{equation}
    h(\tilde{z}) = \sum_{k=3}^N \frac{h_{(k)}}{\tilde{z}^{k/3}} \, , \qquad 
\eta(\tilde{z}) = \bar{q} + \sum_{k=3}^N \frac{\eta_{(k)}}{\tilde{z}^{k/3}} \, ,
\end{equation}
where we have introduced the normalized coordinate
\be
\tilde{z} \equiv \frac{z}{\ukk} \, .
\ee
With the help of the equations of motion (\ref{eomeom}) we find up to order $N=10$, 
\begin{subequations} \label{UVexp}
\bea
h(\tilde{z}) &=& h_{(3)}\left[\frac{1}{\tilde{z}}+\frac{\alpha_5}{\tilde{z}^{5/3}} + \frac{\alpha_7}{\tilde{z}^{7/3}} +(h_{(3)}+\eta_{(3)})\frac{\alpha_{8}}{\tilde{z}^{8/3}} + \frac{\alpha_9}{\tilde{z}^{3}}+(h_{(3)}+\eta_{(3)})\frac{\alpha_{10}}{\tilde{z}^{10/3}}+\ldots \right], \label{hexp1}\\[2ex]
\eta(\tilde{z}) &=& \bar{q}- h(\tilde{z}) +(h_{(3)}+\eta_{(3)})\left(\frac{1}{\tilde{z}}-\frac{1}{3\tilde{z}^3}\right) + h_{(3)}^2\left(\frac{\beta_8}{\tilde{z}^{8/3}}+\frac{\beta_{10}}{\tilde{z}^{10/3}}\right) +\ldots \, ,
\eea
\end{subequations}
where 
\begin{subequations}
\bea
&&\alpha_5 = \frac{2\lambda_0^2\bar{q}^2}{5u_{\rm KK}} \, ,\quad 
\alpha_7 = \frac{2\lambda_0^4\bar{q}^4}{35u_{\rm KK}^2} \, ,\quad 
\alpha_8 = \frac{\lambda_0^2\bar{q}}{5u_{\rm KK}} \, , \quad 
\alpha_9 = \frac{4\lambda_0^6\bar{q}^6}{945u_{\rm KK}^3} + \frac{2\lambda_0 \bar{n}_B \bar{q}}{9u_{\rm KK}^3} - \frac{1}{3}  \, , \quad \alpha_{10} = \frac{2\lambda_0^4 \bar{q}^3}{35 u_{\rm KK}^2}, \\[2ex]
&&\beta_8 = \frac{\lambda_0^2 \bar{q}}{5u_{\rm KK}} \, , \qquad \beta_{10} = \frac{16\lambda_0^4 \bar{q}^3}{175 u_{\rm KK}^2} \, .
\eea
\end{subequations}
The axial currents can be expressed in terms of the leading coefficients of this expansion, 
\begin{subequations} \label{currexp}
\bea
\bar{J}_{A,1}^1 = \bar{J}_{A,2}^2 &=& \frac{3}{8}u_{\rm KK}^{3/2}\left[(1+\tilde{z}^2)h'(\tilde{z})\right]_{\infty} =-\frac{3}{8}u_{\rm KK}^{3/2} h_{(3)} \, , \\[2ex]
\bar{J}_{A,3}^3 &=& \frac{3}{8}u_{\rm KK}^{3/2}\left[(1+\tilde{z}^2)h_3'(\tilde{z})\right]_{\infty} =-\frac{3}{8}u_{\rm KK}^{3/2} (h_{(3)}+\eta_{(3)}) \, .
\eea
\end{subequations}
Therefore, at the stationary point with respect to $\bar{q}$, where $\bar{J}_{A,3}^3 = 0$, we have 
\begin{equation}\label{ha30}
    h_{(3)} + \eta_{(3)}  = 0 \, ,
\end{equation}
which simplifies the expressions (\ref{UVexp}). In our numerical calculation we choose a cutoff $\tilde{z}_\infty$. (For any given order $N$ one can check numerically that $\tilde{z}_\infty$ is chosen sufficiently large.) Then, solving Eq.\ (\ref{hexp1}) for $h_{(3)}$ and inserting the result into $h'(\tilde{z})$ and $\eta(\tilde{z})$ yields 
\begin{subequations} \label{UVV}
\bea
\tilde{z}h'(\tilde{z}) &=&  -h(\tilde{z})\frac{\tilde{z}^2+\frac{5}{3}\alpha_5 \tilde{z}^{4/3}+\frac{7}{3}\alpha_7 \tilde{z}^{2/3}+3\alpha_9}{\tilde{z}^2+\alpha_5 \tilde{z}^{4/3}+\alpha_7 \tilde{z}^{2/3}+\alpha_9} \, , \\[2ex]
\eta(\tilde{z}) &=&  \bar{q} - h(\tilde{z}) + \frac{h^2(\tilde{z}) \tilde{z}^{8/3}(\beta_8\tilde{z}^{2/3}+\beta_{10})}{(\tilde{z}^2+\alpha_5 \tilde{z}^{4/3}+\alpha_7 \tilde{z}^{2/3}+\alpha_9)^2} \, .
\eea
\end{subequations}
These two equations, taken at $\tilde{z}=\tilde{z}_\infty$, replace the two boundary conditions $h(\infty)=0$ and $\eta(\infty)=\bar{q}$ when we solve the equations of motion numerically. Integrals are split into the integral up to $\tilde{z}_\infty$ and the contribution of the ``tail'', the integral over $\tilde{z}\in[\tilde{z}_\infty,\infty]$, where the expansions (\ref{UVexp}) are used in the integrand. Since the equations of motion are coupled to the condition (\ref{extreme1}), which we have written in terms of the differential equation (\ref{k}), we also need to make the boundary condition $k(\infty)=0$ compatible with our cutoff. To this end, we insert the expansions (\ref{UVexp}) into Eq.\ (\ref{k}), expand and integrate [with zero integration constant due to $k(\infty)=0$]. Up to order $N=9$ this yields 
\begin{equation} \label{kexp}
k(\tilde{z}) = -\frac{\lambda_0^2u_{\rm KK}^{1/2}h_{(3)}^2}{3\tilde{z}^{5/3}}\left[\frac{3\bar{q}}{5}+\frac{6\alpha_5\bar{q}}{7\tilde{z}^{2/3}} + \frac{2(\alpha_5^2+2\alpha_7)\bar{q}+\frac{3\bar{n}_B}{\lambda_0 u_{\rm KK}^2}}{6\tilde{z}^{4/3}}\right] \, . 
\end{equation}
This relation, taken at $\tilde{z}=\tilde{z}_\infty$, replaces the boundary condition  $k(\infty)=0$. 

When we are interested in results for nonzero axial current $\bar{J}_{A,3}^3$ we cannot use Eq.\ (\ref{ha30}) and additional terms appear. Up to order $N=7$, Eqs.\ (\ref{UVV}) are then replaced by 
\begin{subequations}\label{zh}
\bea
\tilde{z}h'(\tilde{z}) &=&  -h(\tilde{z})\frac{\tilde{z}^2+\frac{5}{3}\alpha_5 \tilde{z}^{4/3}+\frac{7}{3}\alpha_7 \tilde{z}^{2/3}}{\tilde{z}^2+\alpha_5 \tilde{z}^{4/3}+\alpha_7 \tilde{z}^{2/3}} \, , \\[2ex]
\tilde{z}[h'(\tilde{z})+\eta'(\tilde{z})]&=& -[h(\tilde{z})+\eta(\tilde{z})-\bar{q}]  \, .
\eea
\end{subequations}
The currents can be computed from 
\begin{subequations}
\bea
h_{(3)}&=& \frac{\tilde{z}^3h(\tilde{z})}{\tilde{z}^2+\alpha_5\tilde{z}^{4/3}+\alpha_7\tilde{z}^{2/3}} \, , \\[2ex]
h_{(3)}+\eta_{(3)} &=& \tilde{z}[h(\tilde{z})+\eta(\tilde{z})-\bar{q}] \, ,
\eea
\end{subequations}
evaluated at $\tilde{z}_\infty$ and inserted into Eqs.\ (\ref{currexp}), which can be used as a numerical check to be compared with the result obtained from Eqs.\ (\ref{extreme1}) and (\ref{unphys}). In the case of a nonzero axial current $\bar{J}_{A,3}^3$, condition (\ref{extreme1}) does not apply and we do not need an equivalent of Eq.\ (\ref{kexp}).

\section{Derivation of anisotropic speed of sound}
\label{app:sound}

In this appendix, we derive the speed of sound from hydrodynamics for a system with a nonzero source $\vec{q}$ associated to a current $\vec{J}$. This current plays the role of the axial current $\vec{J}_{A,a=3}$ in the main part. Hence we do not assume any conservation equation for $\vec{J}$, and eventually we are interested in the situation $\vec{J}=0$. 
We start from the (non-dissipative) energy-momentum tensor, where, besides the four-velocity $u^\mu$, a second four-vector, denoted by $w^\mu$, must be included to account for the three-vector $\vec{q}$,  
\begin{equation}
\label{energymom}
    T^{\mu\nu} = (\epsilon+P_\perp)u^\mu u^\nu + \Delta P w^\mu w^\nu -g^{\mu\nu}P_\perp  \, . 
\end{equation}
The difference between longitudinal and transverse pressure components $P_{||}$ and $P_\perp$ is 
\begin{equation}
    \Delta P \equiv P_{||}-P_\perp = \vec{q}\cdot \vec{J} \, ,
\end{equation}
and we have  
\be
u_\mu u^\mu = 1 \, , \qquad w_\mu w^\mu = -1 \, , \qquad u_\mu w^\mu = 0 \, ,
\ee
where the convention for the metric tensor $g^{\mu\nu}= {\rm diag}(1,-1,-1,-1)$ has been used. In the rest frame of the fluid,
\bea
u^\mu \equiv(1,0,0,0) \, , \qquad  w^\mu \equiv (0, \hat{\vec{q}}) \, , 
\eea
and, if $\vec{q}$ is aligned with the 3-direction, $T^{\mu\nu}={\rm diag}(\epsilon,P_\perp,P_\perp,P_{||})$, with the energy density $\epsilon$.   
There is no mixed term of the form $u^\mu w^\nu$ in the energy-momentum tensor because this would imply a nonzero momentum in the rest frame of the fluid. 
In a general reference frame given by the three-velocity $\vec{v}$, 
\bea
u^\mu = (\gamma, \gamma \vec{v}) \, , \qquad w^\mu = \left(\gamma \vec{v}\cdot \hat{\vec{q}}, \hat{\vec{q}} + (\gamma-1)\hat{\vec{v}}\cdot\hat{\vec{q}} \, \hat{\vec{v}}\right),
\eea
with the usual Lorentz factor $\gamma = 1/\sqrt{1 - v^2}$. Restricting ourselves to zero temperature, we have the thermodynamic relation 
\begin{equation}
    P_\perp =  - \epsilon + \mu n  \, ,
\end{equation}
where chemical potential $\mu$ and number density $n$ correspond to a conserved charge with current 
\be
j^\mu = nu^\mu \, . 
\ee
In our context, $\mu$ and $n$ correspond to baryon charge (for notational convenience we write $\mu$ and $n$ instead of $\mu_B$ and $n_B$ in this appendix). Importantly, the current $\vec{J}$ is associated with a different -- axial -- charge.  We consider the grand canonical ensemble where $P_\perp$ depends on $\mu$ and $\vec{q}$, 
\begin{equation}
\label{dPperp}
dP_\perp = nd\mu-\vec{J}\cdot d\vec{q} \, .
\end{equation} 
Charge conservation and energy-momentum conservation are 
\begin{equation}
    \partial_\mu j^\mu = \partial_\mu T^{\mu \nu} = 0\, .
\end{equation}
Using Eq.\ (\ref{dPperp}), we write these equations as 
\begin{subequations}\label{cons}
\bea
0
&=& n\partial_\mu u^\mu + \frac{\partial n}{\partial \mu}u^\mu \partial_\mu \mu  - \frac{\partial J_i}{\partial \mu} u^\mu \partial_\mu q_i \, , \\[2ex]
0 &=& \mu n u^\mu \partial_\mu u^\nu +   \vec{q}\cdot \vec{J} (w^\mu \partial_\mu w^\nu+ w^\nu \partial_\mu w^\mu) + \left(nu^\nu u^\mu\partial_\mu -n\partial^\nu-q_i\frac{\partial n}{\partial q_i}w^\nu w^\mu\partial_\mu \right)\mu\non[2ex]
&&+ \left[J_i w^\nu w^\mu \partial_\mu +J_i \partial^\nu+q_j\frac{\partial J_i}{\partial q_j}w^\nu w^\mu \partial_\mu \right]q_i \, .
\eea
\end{subequations}
To compute the sound modes we linearize these equations, keeping only the leading order in $v$ and in the derivatives,
\begin{subequations}\label{cons1}
\bea
0&\simeq& n\nabla\cdot\vec{v} +\frac{\partial n}{\partial \mu}\partial_t\mu -\frac{\partial\vec{J}}{\partial \mu}\cdot \partial_t \vec{q} \, , \\[2ex]
0&\simeq& J_i(\hat{q}_j\hat{\vec{q}}\cdot\nabla  v_j +\partial_t)q_i \, , \\[2ex]
0&\simeq& \left(n\partial_i-q_j\frac{\partial n}{\partial q_j}\hat{q}_i \hat{\vec{q}}\cdot\nabla  \right)\mu +\left(\mu n \delta_{ij}+ \vec{q}\cdot\vec{J} \hat{q}_i\hat{q}_j\right)\partial_t v_j +\hat{\vec{q}}\cdot \vec{J} \left[(\delta_{i j}-\hat{q}_i\hat{q}_j) \hat{\vec{q}}\cdot \nabla q_j +\hat{q}_i(\delta_{\ell j}-\hat{q}_\ell\hat{q}_j)\partial_\ell q_j\right]\non[2ex]
&&+\left[-J_j \partial_i+\left(J_j +q_\ell\frac{\partial J_j }{\partial q_\ell}\right)\hat{q}_i \hat{\vec{q}}\cdot \nabla \right]q_j \, .
\eea
\end{subequations}
Next, we introduce the fluctuations 
\begin{equation}
    \mu(\vec{x},t) = \mu + \delta\mu \, e^{i(\omega t-\vec{k}\cdot\vec{x})} \, ,\qquad \vec{q}(\vec{x},t) = \vec{q} + \delta\vec{q}\,  e^{i(\omega t-\vec{k}\cdot\vec{x})} \, , \qquad 
\vec{v}(\vec{x},t) =  \delta \vec{v}\,  e^{i(\omega t-\vec{k}\cdot\vec{x})} \, .
\end{equation}
We align the $z$-axis with $\vec{q}$ and choose the $y$-axis such that the wavevector $\vec{k}$ of the hydrodynamic mode lies in the $y$-$z$-plane. Hence, with $\theta$ denoting the angle between $\vec{q}$ and $\vec{k}$,
\begin{equation}
    \vec{q} = (0, 0, q) \, ,\qquad \vec{J} = (0, 0, J)   \, , \qquad 
\vec{k} = (0, k \sin \theta, k \cos \theta) \, .
\end{equation}
Inserting this into the conservation equations yields
\begin{subequations} \label{JJ}
\bea
0&=& \omega \frac{\partial n}{\partial \mu}\delta\mu  - nk (\sin\theta\,\delta v_y +\cos\theta\, \delta v_z) - \omega\frac{\partial J}{\partial \mu}\delta q_z \, , \\[2ex]
\label{second}
0&=&J( \omega\delta q_z - q k\cos\theta\, \delta v_z)   \, , \\[2ex]
\label{third}
0&=& \omega\mu n\, \delta v_x - J k\cos\theta\, \delta q_x   \, , \\[2ex]
\label{fourth}
0&=& -nk\sin\theta\, \delta\mu + \omega\mu n\, \delta v_y -J k(\cos\theta\, \delta q_y - \sin\theta\, \delta q_z) \, , \\[2ex]
0&=& -\left(n- q\frac{\partial n}{\partial q}\right) k\cos\theta \, \delta\mu +\omega (\mu n+q J) \, \delta v_z- J k\sin\theta\, \delta q_y   -q\frac{\partial J}{\partial q} k\cos\theta\, \delta q_z \, .
\eea
\end{subequations} 
We may now set $J=0$, i.e., we only consider fluctuations that do not move the system away from the  stationary point. In this case, Eq.\ (\ref{second}) is fulfilled trivially, and the transverse fluctuations of the CDW wavevector $\delta q_x$ and $\delta q_y$ drop out. Furthermore, from Eqs.\ (\ref{third}) and (\ref{fourth}) we obtain 
\begin{equation}
  \delta v_x =0 \, , \qquad   \delta v_y = \frac{k \sin \theta}{\omega \mu} \delta \mu \, .
\end{equation}
We are left with 2 conditions for the 3 fluctuations $\delta v_z, \delta \mu$ and $\delta q_z$. We use these conditions to derive two different modes. Firstly, let us assume that there are no fluctuations in the chemical potential, $\delta\mu=0$. Then we find $\omega = ck$ 
with 
\begin{equation}
        c^2  = \frac{q}{\mu}\frac{\partial J}{\partial q}\left(\frac{\partial n}{\partial q}\right)^{-1} \cos^2\theta \, .
\end{equation}
We see that this mode is quadratic (or higher order), $\omega\sim {\cal O}(k^2)$, in the direction perpendicular to $\vec{q}$. Identifying this mode with the Goldstone mode from the locking of chiral and translational symmetries, this is in agreement with Ref.\
\cite{Lee:2015bva}. For the purpose of this paper, where we are mainly interested in a measure for the anisotropy due to the CDW, we focus on the modes that do not include fluctuations of the CDW wavevector, $\delta\vec{q}=0$. In this case, we find $\omega = ck$ with 
\begin{equation}
    \label{anisotrop}
        c^2 = c_{||}^2\cos^2\theta + c_\perp^2\sin^2\theta  \, , 
\end{equation}
with $c_{||}$ and $c_\perp$ given by Eq.\ (\ref{cc}) in the main part. Inserting the sound velocity back into the conservation equations (\ref{JJ}) yields Eq.\ (\ref{dvv}) in the main part, where we have identified $\delta v_{||}=\delta v_z$, $\delta v_{\perp}=\delta v_y$.

Solving the system of equations (\ref{JJ}) with nonzero $J$ and setting $J=0$ in the end yields different modes. We have checked that the  conclusions in the main part are unchanged in that case: Again, the results of the nucleon-meson model yield $c_{||}/c_\perp \le 1$, while this bound does not hold for our holographic results.

\bibliography{references}

\end{document}